\documentclass[acmsmall,screen,nonacm]{acmart}
\usepackage{microtype}

\acmConference[Conference \the\year]{The 1st Conference on Conferences}{1 - 4 January, \the\year}{City, Country}

\usepackage{tabularx}
\usepackage{booktabs}

\usepackage{xspace}

\usepackage{enumitem}

\usepackage{wrapfig}

\usepackage{listings}
\usepackage[scaled]{beramono}
\newcommand*\LSTfont{\Small\fontencoding{T1}\ttfamily\SetTracking{encoding=*}{-60}\lsstyle}
\usepackage{multicol}

\usepackage{mathpartir}

\usepackage{tikz}
\usetikzlibrary{positioning}

\usepackage{setspace,caption}
\usepackage{flushend}

\usepackage{hyperref}
\usepackage{url}

\usepackage{makecell}

\usepackage{cleveref}

\usepackage{subcaption}

\usepackage{pgfplots}

\usepackage{xcolor}

\usepackage{multirow}

\definecolor{diffaddbg}{RGB}{232,245,233}
\definecolor{diffdelbg}{RGB}{252,232,230}
\definecolor{diffaddfg}{RGB}{0,110,0}
\definecolor{diffdelfg}{RGB}{160,0,0}

\newcommand{\diffadd}[1]{%
  \colorbox{diffaddbg}{\makebox[\dimexpr\linewidth-2\fboxsep\relax][l]{\textcolor{diffaddfg}{#1}}}%
}
\newcommand{\diffdel}[1]{%
  \colorbox{diffdelbg}{\makebox[\dimexpr\linewidth-2\fboxsep\relax][l]{\textcolor{diffdelfg}{#1}}}%
}

\begin{document}

\newcommand{\theTypeInferenceFramework}{the Type Inference Framework\xspace}
\newcommand{\TheTypeInferenceFramework}{The Type Inference Framework\xspace}
\newcommand{\TIF}{TIF\xspace}
\newcommand{\Acrylic}{Acrylic\xspace}
\newcommand{\Tool}{Acrylic\xspace}
\newcommand{\toolShort}{Acrylic\xspace}

\newcommand{\conferencePageLimit}{25}

\newif\iflongversion
\ifdefined\createlongversion
  \longversiontrue
\fi
\newcommand{\longversion}[1]{\iflongversion #1\else\relax\fi}

\newif\ifanonymous
\anonymoustrue

\newcommand{\anonurl}[1]{\ifanonymous URL removed for anonymity.\else\url{#1}\fi}
\newcommand{\footnoteanonurl}[1]{\footnote{\anonurl{#1}}}

\def\|#1|{\mathid{#1}}
\newcommand{\mathid}[1]{\ensuremath{\mathit{#1}}}
\def\<#1>{\codeid{#1}}
\protected\def\codeid#1{\ifmmode{\mbox{\smaller\ttfamily{#1}}}\else{\smaller\ttfamily #1}\fi}

\newlist{researchquestions}{enumerate}{1}
\setlist[researchquestions]{label*=\textbf{RQ\arabic*}}

\newcommand{\trule}[2]{\[\frac{#1}{#2}\]}
\newcommand{\truleinline}[2]{\ensuremath{#1\mathrel{\vdash}#2}}
\newcommand{\hastype}[1]{\mathbin{:}\trtext{#1}}
\newcommand{\trcode}[1]{\codeid{\smaller\smaller #1}}
\newcommand{\trtext}[1]{\mbox{\smaller\smaller #1}}
\newcommand{\trquoted}[1]{\trcode{"}#1\trcode{"}}

\newcommand{\cvar}{c}

\newcommand{\disposeLoop}{\textsf{dis\-pose\-Loop}}
\newcommand{\throw}{\textsf{throw}}
\newcommand{\return}{\textsf{return}}
\newcommand{\Creates}{\textsf{@Creates}\xspace}
\newcommand{\QualN}{\textsf{@N}\xspace}
\newcommand{\QualO}{\textsf{@O}\xspace}

\newcommand{\numTypeSystems}{11\xspace}
\newcommand{\numModifiedTypeSystems}{2\xspace}
\newcommand{\numProjects}{12\xspace}
\newcommand{\numLOC}{88,680\xspace}
\newcommand{\numHumanAnnos}{803\xspace}
\newcommand{\percentInferred}{39\%\xspace}
\newcommand{\warningReductionPercent}{45\%\xspace}
\newcommand{\tsSpecificLoC}{61\xspace}

\hyphenation{type-state}
\hyphenation{null-able}

\hyphenation{data-flow}
\hyphenation{check-er}
\hyphenation{sub-check-er}

\setlength{\leftmargini}{.75\leftmargini}
\setlength{\leftmarginii}{.75\leftmarginii}
\setlength{\leftmarginiii}{.75\leftmarginiii}

\newcommand{\prefigcaption}{\vspace{-5pt}}
\newcommand{\posttablecaption}{\vspace{-5pt}}

\addtolength{\textfloatsep}{-.25\textfloatsep}
\addtolength{\dbltextfloatsep}{-.25\dbltextfloatsep}
\addtolength{\floatsep}{-.25\floatsep}
\addtolength{\dblfloatsep}{-.25\dblfloatsep}

\newcommand{\zph}{\phantom{0}}
\newcommand{\zzph}{\phantom{00}}

\newcommand{\ie}{i.e.,\xspace}
\newcommand{\eg}{e.g.,\xspace}

\newcommand{\Owning}{\<@Own\-ing>\xspace}
\newcommand{\NotOwning}{\<@Not\-Own\-ing>\xspace}
\newcommand{\CalledMethodsBottom}{\<@Call\-ed\-Meth\-ods\-Bottom>\xspace}
\newcommand{\CalledMethods}{\<@Call\-ed\-Meth\-ods>\xspace}
\newcommand{\EnsuresCalledMethods}{\<@En\-sures\-Call\-ed\-Meth\-ods>\xspace}
\newcommand{\MustCall}{\codeid{@Must\-Call}\xspace}
\newcommand{\MustCallAlias}{\codeid{@Must\-Call\-Alias}\xspace}
\newcommand{\MustCallUnknown}{\codeid{@Must\-Call\-Unknown}\xspace}
\newcommand{\CreatesMustCallFor}{\<@Creates\-Must\-Call\-For>\xspace}
\newcommand{\ResetMustCall}{\@CreatesMustCallFor}
\newcommand{\Calls}{\<@Calls>\xspace}
\newcommand{\NotOwningCollection}{\<@Not\-Own\-ing\-Col\-lec\-tion>\xspace}
\newcommand{\OwningCollection}{\<@Own\-ing\-Col\-lec\-tion>\xspace}
\newcommand{\OwningCollectionWithoutObligation}{\<@Own\-ing\-Col\-lec\-tion\-With\-out\-Ob\-li\-ga\-tion>\xspace}
\newcommand{\OwningCollectionBottom}{\<@Own\-ing\-Col\-lec\-tion\-Bot\-tom>\xspace}
\newcommand{\CollectionFieldDestructor}{\<@Col\-lec\-tion\-Field\-De\-struct\-or>\xspace}
\newcommand{\TryWithResources}{\<try-\discretionary{}{}{}with-\discretionary{}{}{}resources>\xspace}
\newcommand{\AutoCloseable}{\<Auto\-Close\-able>\xspace}

\newcommand{\EvalBenchTotal}{100}
\newcommand{\EvalBenchScored}{\EvalBenchTotal}
\newcommand{\EvalBenchSanity}{9}

\newcommand{\EvalBenchLeak}{40}
\newcommand{\EvalBenchNoLeak}{60}

\newcommand{\EvalSanityTN}{9}
\newcommand{\EvalSanityFP}{0}
\newcommand{\EvalSanityTotal}{9}

\newcommand{\EvalBenchUnsure}{0}
\newcommand{\EvalBenchIncluded}{100}

\newcommand{\EvalTP}{40}
\newcommand{\EvalFP}{22}
\newcommand{\EvalFN}{0}
\newcommand{\EvalTN}{38}

\newcommand{\EvalVerifiedTotal}{\fpeval{\EvalTN+\EvalFN}}
\newcommand{\EvalViolationTotal}{\fpeval{\EvalTP+\EvalFP}}
\newcommand{\EvalTotal}{\fpeval{\EvalTP+\EvalFP+\EvalFN+\EvalTN}}

\newcommand{\EvalPrecision}{\fpeval{round(100*(\EvalTP)/(\EvalTP+\EvalFP),0)}\%}
\newcommand{\EvalRecall}{\fpeval{round(100*(\EvalTP)/(\EvalTP+\EvalFN),0)}\%}
\newcommand{\EvalAccuracy}{\fpeval{round(100*(\EvalTP+\EvalTN)/(\EvalTotal),0)}\%}
\newcommand{\EvalSpecificity}{\fpeval{round(100*(\EvalTN)/(\EvalTN+\EvalFP),0)}\%}
\newcommand{\EvalFPRate}{\fpeval{round(100*(\EvalFP)/(\EvalBenchNoLeak),0)}\%}
\newcommand{\EvalLeakPrevalence}{\fpeval{round(100*(\EvalBenchLeak)/(\EvalBenchScored),0)}\%}

\newcommand{\EvalExtraWarnTotal}{29}
\newcommand{\EvalExtraWarnRate}{\fpeval{round(100*(\EvalExtraWarnTotal)/(\EvalBenchScored),0)}\%}

\newcommand{\EvalTPExtraWarn}{13}
\newcommand{\EvalTPNoExtraWarn}{\fpeval{\EvalTP-\EvalTPExtraWarn}}
\newcommand{\EvalTPExtraWarnRate}{\fpeval{round(100*(\EvalTPExtraWarn)/(\EvalTP),1)}\%}

\newcommand{\EvalLeakFixAttempted}{40}
\newcommand{\EvalLeakFixNotAttempted}{0}
\newcommand{\EvalLeakFixAttemptRate}{\fpeval{round(100*(\EvalLeakFixAttempted)/(\EvalBenchLeak),1)}\%}

\newcommand{\EvalLeakFixLeakReportFree}{29}
\newcommand{\EvalLeakFixStillLeakReport}{11}

\newcommand{\EvalRepairLeakReportFreeGivenAttempt}{\fpeval{round(100*(\EvalLeakFixLeakReportFree)/(\EvalLeakFixAttempted),0)}\%}
\newcommand{\EvalRepairLeakReportFreeOverall}{\fpeval{round(100*(\EvalLeakFixLeakReportFree)/(\EvalBenchLeak),0)}\%}
\newcommand{\EvalRepairFFPRate}{\fpeval{round(100*(\EvalLeakFixStillLeakReport)/(\EvalLeakFixAttempted),0)}\%}

\newcommand{\EvalLeakFixKindLeakFix}{36}
\newcommand{\EvalLeakFixKindLeakFixVerified}{25}
\newcommand{\EvalLeakFixKindLeakFixRate}{\fpeval{round(100*(\EvalLeakFixKindLeakFixVerified)/(\EvalLeakFixKindLeakFix),1)}\%}

\newcommand{\EvalLeakFixKindBoth}{4}
\newcommand{\EvalLeakFixKindBothVerified}{4}
\newcommand{\EvalLeakFixKindBothRate}{\fpeval{round(100*(\EvalLeakFixKindBothVerified)/(\EvalLeakFixKindBoth),1)}\%}

\newcommand{\EvalLeakFixKindOther}{1}
\newcommand{\EvalLeakFixKindOtherVerified}{0}
\newcommand{\EvalLeakFixKindOtherRate}{\fpeval{round(100*(\EvalLeakFixKindOtherVerified)/(\EvalLeakFixKindOther),1)}\%}

\newcommand{\EvalFNRate}{\fpeval{round(100*(\EvalFN)/(\EvalBenchLeak),0)}\%}

\newcommand{\EvalFPColToArray}{0}
\newcommand{\EvalFPRemoveTransfer}{8}
\newcommand{\EvalFPConditionalCleanup}{5}
\newcommand{\EvalFPUnsupportedLoop}{4}
\newcommand{\EvalFPClearOnNotOwning}{1}
\newcommand{\EvalFPCantModel}{4}
\newcommand{\EvalFPOther}{0}

\newcommand{\EvalFFPConditionalCleanup}{5}
\newcommand{\EvalFFPRemoveTransfer}{4}
\newcommand{\EvalFFPIteratorTransfer}{1}
\newcommand{\EvalFFPConditionalAssignmentCtor}{1}
\newcommand{\EvalFFPColToArray}{0}
\newcommand{\EvalFFPOther}{0}

\newcommand{\EvalUnverifiedAfterFix}{\EvalLeakFixStillLeakReport}

\newcommand{\EvalFPTransferGaps}{\fpeval{\EvalFPColToArray + \EvalFPRemoveTransfer + \EvalFPClearOnNotOwning}}
\newcommand{\EvalFFPTransferGaps}{\fpeval{\EvalFFPRemoveTransfer + \EvalFFPIteratorTransfer + \EvalFFPColToArray}}

\newcommand{\EvalFPLifecycleGaps}{\fpeval{\EvalFPConditionalCleanup}}
\newcommand{\EvalFFPLifecycleGaps}{\fpeval{\EvalFFPConditionalCleanup + \EvalFFPConditionalAssignmentCtor}}

\newcommand{\EvalFPDisposalCertGaps}{\fpeval{\EvalFPUnsupportedLoop}}
\newcommand{\EvalFFPDisposalCertGaps}{0}

\newcommand{\EvalFPBoundaryOtherGaps}{\fpeval{\EvalFPCantModel}}
\newcommand{\EvalFFPBoundaryOtherGaps}{0}

\newcommand{\EvalPRSubmitted}{28}
\newcommand{\EvalPRMerged}{17}
\newcommand{\EvalPROpen}{11}

\newcommand{\EvalAnnTotal}{276}
\newcommand{\EvalAnnMedian}{3}
\newcommand{\EvalAnnMean}{2.76}
\newcommand{\EvalAnnMax}{11}
\newcommand{\EvalAnnZero}{15}

\newcommand{\RlcCmpPRSubmitted}{4}
\newcommand{\RlcCmpPRMerged}{3}
\newcommand{\RlcCmpPROpen}{1}

\newcommand{\CFVersion}{4.1.0}
\newcommand{\LoCCmp}{5,043}

\newcommand{\EvalAllPRSubmitted}{\fpeval{\EvalPRSubmitted+\RlcCmpPRSubmitted}\xspace}

\newcommand{\EvalAllPRMerged}{\fpeval{\EvalPRMerged+\RlcCmpPRMerged}\xspace}

\title{Verifying Resource Leak Freedom in Collections of Resources}

\author{Sascha Kehrli}
\authornote{Both authors contributed equally to this research.}
\affiliation{%
  \institution{Max Planck Institute for Software Systems}
  \city{Saarbr\"{u}cken}
  \country{Germany}}
\email{skehrli@mpi-sws.org}

\author{Sanjay Malakar}
\authornotemark[1]
\affiliation{%
  \institution{University of California, Riverside}
  \city{Riverside}
  \state{CA}
  \country{USA}}
\email{smala009@ucr.edu}

\author{Michael D. Ernst}
\affiliation{%
  \institution{University of Washington}
  \city{Seattle}
  \state{WA}
  \country{USA}}
\email{mernst@cs.washington.edu}

\author{Martin Kellogg}
\affiliation{%
  \institution{New Jersey Institute of Technology}
  \city{Newark}
  \state{NJ}
  \country{USA}}
\email{martin.kellogg@njit.edu}

\author{Manu Sridharan}
\affiliation{%
  \institution{University of California, Riverside}
  \city{Riverside}
  \state{CA}
  \country{USA}}
\email{manu@cs.ucr.edu}

\begin{abstract}
A resource leak occurs when a system resource{\,---\,}such as a socket, file
handle, or database connection{\,---\,}is not disposed. Previous work on the
Resource Leak Checker (RLC) has
shown how to modularly verify the absence of leaks for individual resources.
However, RLC cannot verify resource management through
\emph{resource collections}, where resource objects are stored in mutable
collections such as lists or sets, added and removed over time, and finally disposed in bulk.
Such patterns arise, e.g., in resource pools and server lifecycle management.

This paper presents a modular static analysis that checks that resource collections
in real-world Java programs are leak-free, without requiring changes to the programming model.
Our analysis design is based on three ideas: a \emph{collective obligation} abstraction that treats a
collection as carrying the disposal responsibility for its current contents;
\emph{exact ownership} of resource collections, which prevents untracked aliases from
performing mutations that introduce new disposal obligations; and analysis of \emph{certified disposal
loops}, which checks that bulk-disposal code disposes all relevant elements. Together,
these techniques track the disposal obligation of resources placed in a
collection until the obligation is discharged. Our approach also handles
owning collection fields, whose disposal responsibility is tied to
the lifetime of the enclosing object.
We formalize these ideas in a core model and sketch a soundness proof.

We implemented our approach in \Acrylic, a modular static checker for Java.
We evaluated it on a dataset of \EvalBenchScored{}
minimized Java programs derived from open-source repositories.
\Acrylic achieves \EvalPrecision{} precision and \EvalRecall{} recall on this dataset.
We also compared \Acrylic with RLC on four open-source projects from the original RLC evaluation:
\Acrylic avoided RLC's false positives on resource collections and found leaks that RLC missed.
Across both evaluations, we filed \EvalAllPRSubmitted upstream pull requests
for leaks reported by \Acrylic, of which \EvalAllPRMerged have been merged.

\label{sec:abstract-dummy-for-etags}

\end{abstract}

\maketitle

\section{Introduction}
\label{sec:introduction}
Finite system resources{\,---\,}such as sockets, file handles, and database
connections{\,---\,}often require explicit cleanup even in garbage-collected
languages like Java, through method calls such as \<close()>. We refer to
performing this required cleanup as \emph{disposal}. A resource leak occurs
when such a resource is not disposed.
Resource leaks can cause serious reliability and performance problems,
such as file-descriptor exhaustion, out-of-memory conditions, or denial of
service. Leak detection has therefore long been an important research
problem~\cite{GhanavatiEMSE20, TorlakChandraICSE10}.

Some
systems manage resources \emph{collectively} by
storing them in mutable collections such as lists or sets and later disposing them in bulk;
we call such collections \emph{resource collections}.
One scenario is pooling, where a system
maintains a collection of reusable connections or channels for
efficiency rather than repeatedly creating and tearing them down~\cite{httpclient-pool,jdk-httpclient}.
Another is lifecycle management in server infrastructure,
where a system tracks many long-lived resources, such as active network
connections, and closes them together~\cite{netty-channelgroup}.
Utility methods that bulk-dispose all resources in a collection appear in widely used libraries and frameworks~\cite{lucene-ioutils,arrow-autocloseables,hadoop-ioutils}.
Hence, there is a clear need for tooling to check that resources managed through such
collections are disposed.

This paper presents a modular static analysis for verifying the disposal of resources
managed through mutable collections.
Ideally, such an analysis would be sound; precise (few false
positives); applicable to existing code with modest annotation
effort; and efficient enough for continuous integration (CI).\looseness=-1

Language-level mechanisms only partially address this problem for existing Java
code. Java's \TryWithResources automates disposal of lexically scoped
\AutoCloseable resources.  But collections do not provide a built-in operation to dispose all contained resources.  Even for a collection encapsulated in an
\AutoCloseable object, \TryWithResources does not ensure that the
object's \<close()> method disposes every resource in the collection.
Our goal is to verify disposal of resources managed through
mutable collections in existing Java programs, without changing their
programming model.%

Existing resource-leak analyses typically
reason about \emph{individual} resources, not evolving collections of
resources.
Whole-program resource analysis is typically too
expensive for running in CI~\cite{TorlakChandraICSE10}.
The Eclipse Java compiler can recommend \TryWithResources for unclosed
\AutoCloseable\ values~\cite{EclipseAvoidLeaks}, but its
analysis is not collection-aware. Likewise, mainstream industrial analyzers for unclosed
streams, sockets, and database resources, such as
Infer~\cite{InferTool} and CodeQL~\cite{CodeQLInputResourceLeak}, do not
reason about evolving collections.
The Resource Leak Checker~\cite{KelloggSSE2021} is sound and
modular for individual resources, but it does not track disposal
responsibility through collections and therefore
reports a warning whenever a resource is stored in a collection.

Mutable resource collections cannot be handled
by simply reusing reasoning designed for individual resources. A
collection may gain and lose elements over time, may be mutated through
multiple aliases, and is typically disposed by bulk-disposal code rather than
a single disposal call.
Our approach builds on three key ideas.
First, it
summarizes the evolving disposal responsibility of a mutable resource
collection with a single \emph{collective obligation}.
Second, it makes
this abstraction modularly checkable by enforcing \emph{exact ownership} of
resource collections: at most one owning reference may perform
obligation-changing mutations, while non-owning aliases are restricted to
uses that preserve disposal reasoning, such as observing the collection's
elements.
Third, the collective obligation is discharged through \emph{certified disposal loops},
which our approach recognizes and checks to ensure that they dispose all relevant
elements.

In summary, this paper makes the following contributions:
\begin{itemize}
  \item A \textbf{modular static verification framework} for leak freedom
    of mutable resource collections.
    We formalize the framework in a core model and give a soundness proof
    sketch.

  \item A \textbf{combined type-and-dataflow analysis} that realizes
     this framework, implemented for Java in a tool named \Acrylic.

  \item A \textbf{new dataset} of \EvalBenchTotal{}
    minimized Java programs derived from resource-collection usages in
    open-source projects, which we will release to facilitate future research.

  \item An evaluation showing that \Acrylic achieves \textbf{\EvalPrecision{}
    precision} and \textbf{\EvalRecall{} recall} on the dataset.
    We also compared \Acrylic with RLC on four open-source Java projects previously
    used in RLC's evaluation.
    Across both evaluations, we filed \textbf{\EvalAllPRSubmitted} upstream pull
    requests for leaks reported by \Acrylic, \textbf{\EvalAllPRMerged} of which have
    been merged at the time of writing.
\end{itemize}

Note that for practicality, by default \Acrylic ignores certain built-in types of exceptions in its analysis, e.g., \<NullPointerException>; see \cref{sec:exception-handling} for details.  When this paper refers to \Acrylic as performing verification, it is with respect to a model that ignores such exceptions.

\newpage
\section{Overview and Motivation}
\label{sec:example}

\begin{figure}[t]
\centering
\begin{lstlisting}[basicstyle=\scriptsize\ttfamily,escapechar=|]
class PinpointBootStrap {
  void appendToBootstrapClassLoader(Instrumentation inst, BootDir bootDir) {
    List<JarFile> jars = bootDir.openJarFiles(); // opened JarFiles|\label{line:pinpoint-open}|
    // Jar files are used below, but never closed.
    for (JarFile jar : jars) {|\label{line:pinpoint-loop}|
      logger.info(...);
      inst.appendToBootstrapClassLoaderSearch(jar);
    }
    ...
  }
}
\end{lstlisting}
\vspace{-1ex}
\caption{A resource leak simplified from \url{github.com/pinpoint-apm/pinpoint}.
\<openJarFiles()> returns opened \<JarFile>s, which are never closed.
}
\label{fig:overview-local}
\end{figure}

\begin{figure}[t]
\centering
\begin{lstlisting}[basicstyle=\scriptsize\ttfamily,escapechar=|]
class JadxExternalPluginsLoader implements Closeable {
  private final List<URLClassLoader> classLoaders = new ArrayList<>();

  void loadFromJar(Path jar) throws Exception {
    URLClassLoader loader = new URLClassLoader(...);
    classLoaders.add(loader);|\label{line:jadx-add}|
    loadFromClsLoader(loader);
  }

  @Override
  public void close() {
    try {
      for (URLClassLoader loader : classLoaders) {|\label{line:jadx-close-loop}|
        try {
          loader.close();
        } catch (Exception e) {
          /* ignored */
        }
      }
    } finally {
      classLoaders.clear();
    }
  }
}
\end{lstlisting}
\vspace{-1ex}
\caption{Correct closing of resources stored in a field (no leak),
  simplified from \url{github.com/skylot/jadx}.
The class's contract requires clients, after some number of calls to
\<loadFromJar()>, to call \<close()>, which disposes every element of field
\<classLoaders>.
}
\label{fig:overview-field}
\end{figure}

Leak freedom for mutable resource collections is challenging to verify modularly.
The disposal guarantee must cover every
resource in the collection even as its contents are changed, potentially through multiple aliases.
An analysis
must detect when resources in a collection are never disposed, as in
\cref{fig:overview-local}.  And, it must track collection responsibility
across updates and method boundaries until that responsibility is discharged, as in
\cref{fig:overview-field}.  This section explains why previous techniques are insufficient to verify resource collections and how our approach addresses these gaps.

Previous analyses can verify that individual resources (like sockets or file handles) are not leaked.
Each resource has a disposal method, and those verifiers guarantee that
at run time, the disposal method of every allocated resource is explicitly invoked before the program terminates.  The Resource Leak Checker (RLC) verifier~\cite{Shadab25,Shadab23,KelloggSSE2021}, on which our work is based, computes an owner, obligations, and quittances for each resource value at each program point.
The \emph{owner} is the reference through which RLC expects the disposal method to be called.
There may be other, non-owning, aliases to the value.
The \emph{obligations} are an upper bound on the set of methods (such as
\<close()>) that must be called to dispose the value.
A \emph{quittance} is a document that certifies the discharge of a debt or other obligation.
RLC's \emph{quittances} are a lower bound on the methods that have already been called on
the owning expression.
RLC verifies that at any point where the owner is overwritten or goes out of scope, its quittances are a superset of
its obligations.

Unfortunately, none of the above concepts applies as-is to a collection of
resources.

\emph{Obligations.}
A collection of resources is responsible for disposing multiple
individual resources, not just one.  Furthermore, the collection may gain
and/or lose elements over time, which dynamically changes its
obligations{\,---\,}for example, each time a client of \cref{fig:overview-field}
calls \<loadFromJar()>.

\emph{Quittances.}
For an individual resource, disposal is a single method call, (relatively) easy to
identify in source code.  For a collection, disposal can require a loop that
disposes each resource in the collection.  Such a loop must be guaranteed
to dispose every resource: it cannot skip any collection element,
and it must robustly handle any exceptions thrown while closing an element.  A loop that satisfies these conditions is conceptually a single
event{\,---\,}a ``disposal method'' for the collection as a whole.  A
static analysis that handles collections must identify such disposal loops as soundly and
precisely as possible. For example, \cref{fig:overview-local} contains
a loop over the collection, but it does not dispose the resources,
leading to a leak. By contrast, the loop on line~\ref{line:jadx-close-loop} of \cref{fig:overview-field}
calls \<close> to dispose each resource, even if a previous \<loader.close()> call
throws an exception.

\emph{Owner.} For an individual resource, references to the resource other than the owner can typically be ignored without compromising soundness.  These additional aliases may be used to dispose the resource multiple times, but this does no harm, as disposal routines in Java are generally idempotent.  Further, for nearly all individual resource values, an obligation cannot be re-introduced after the resource has been disposed; e.g., a \<FileInputStream> cannot be re-opened after it is closed.  So, while tracking non-owning aliases can improve precision (and in fact RLC does so~\cite{KelloggSSE2021}), it is not required for soundness.

In contrast, Java collections are nearly all mutable.  Hence, tracking only a single owning reference and ignoring other references could be unsound, because any alias could update a collection's obligations.
Suppose owner $a$ disposes all the elements in the collection,
which the verifier certifies by an appropriate quittance.
If another alias $b$ then adds a non-disposed value to the
collection, the quittance of owner $a$ is no longer valid.
Tracking all possible aliases to prevent such cases is prohibitively
expensive{\,---\,}state-of-the-art alias analyses often
take an hour or more even for medium-sized real-world Java programs~\cite{TanLMXS2021}.

Our techniques address these three gaps: a flow-sensitive analysis tracks the collective obligation of each collection, a separate analysis discovers certified disposal loops that can serve as quittances for collective obligations, and exact ownership tracking ensures that only owning references can perform obligation-changing mutations.

\section{Background: The Resource Leak Checker (RLC)}
\label{sec:background}

Here, we give further background on the Resource Leak Checker (RLC)~\cite{Shadab25,Shadab23,KelloggSSE2021}, which our technique extends to collections of resources.
RLC is built on the Checker Framework~\cite{PapiACPE2008} and
verifies \emph{resource-management
specifications} expressed as type qualifiers and method annotations.

\subsection{Must-Call Obligations and Specifications}
\label{sec:bg-mustcall}

RLC models resource management using \emph{must-call obligations}: after a
resource is acquired, the program must eventually invoke a designated
\emph{disposal method} (often \<close()> in Java) on the corresponding object.
RLC's specification language expresses obligations using the \MustCall type
qualifier. The variable declaration \<@MustCall("m")> \<T> \<x;> means that
\<m> is the disposal method of \<x>.

RLC is \emph{modular}: it analyzes one method at a time,
using the following specifications to summarize the effects of calls.
\begin{itemize}[topsep=0pt]
  \item \textbf{Guaranteed calls.} The \Calls method annotation
    specifies that the annotated method invokes the disposal method of a parameter
    before every \emph{non-exceptional} return. This provides a quittance: after the call,
    the caller may treat the argument's obligation as \emph{discharged}.
  \item \textbf{Lightweight ownership.}
    \Owning and \NotOwning annotations indicate whether a reference
    is responsible for discharging must-call obligations.
    Passing a resource to an \Owning parameter transfers its obligation to
    the callee, and an \Owning return type transfers it to the caller.
    For RLC, such annotations impose no restrictions on aliasing or mutation.
\end{itemize}

\subsection{RLC Intraprocedural Verification}
\label{sec:bg-intra}

RLC verifies each method body using three flow-sensitive analyses, which
compute and compare the obligations and quittances of \cref{sec:example}.
\begin{itemize}[topsep=0pt]
  \item The \textbf{Must-Call analysis} computes each expression's obligations:
    an over-approximation of the methods that must be called on it.
    For example, RLC specifies Java's \<Closeable> interface as
  \MustCall\<("close")>, so the obligations of a \<Socket> \<s> include \<close()>.
  \item The \textbf{Called-Methods analysis} computes each expression's quittances:
    an under-ap\-prox\-i\-ma\-tion of the methods that have been called on it.
    After \<s.close()>, the quittances of \<s> include \<close()>.
  \item The \textbf{must-call consistency analysis} checks that when an
    \emph{owning} reference is about to be overwritten or go out of scope, its
    quittances are a superset of its obligations. Otherwise, RLC
    reports a potential resource leak.
\end{itemize}

\subsection{Owning Fields}
\label{sec:bg-fields}
The obligation of an \Owning field is tied to the lifetime of the enclosing object.
That object therefore carries its own must-call obligation: the
disposal method of the enclosing class must be called on it, and that method
must discharge the \Owning field's obligation. For example, a \<Closeable> class with
a field of type \Owning{} \<Socket> must close the socket in its \<close()> method.

\section{Problem and Core Language}
\label{sec:model}

This section formulates the verification problem of leak freedom for \emph{resource
collections}, mutable collections whose
elements may carry a non-empty must-call obligation.
We define a small core language that captures the key operations relevant to verifying resource collections.
The model omits several real-world language details for simplicity; \cref{sec:java} discusses how \Acrylic handles real Java code.

\begin{figure}[t]
  \centering
  \small
  \[
  \begin{array}{@{}rcll@{}}
  P &::=& D^*;\ \mathsf{main}\ \{b_{\mathsf{main}}\} & \textrm{programs} \\[1mm]
  D &::=& \mathsf{class}\ C\;
       \{\ \mathsf{field}\ \mathsf{f}:=\mathsf{newColl}();\ d^*;\
         \mathsf{close}()\ \{b_{\mathsf{close}}\}\} & \textrm{class declarations} \\
  d &::=& a\ m(\mathsf{@}q_p\ p)\mathbin{\to}\mathsf{@}q_r\ \{b_m\} & \textrm{method declarations}\\
  b &::=& s;\tau & \textrm{method bodies} \\
  s &::=& \mathsf{skip}
      \mid r:=\mathsf{newResource}()
      \mid r.\mathsf{close}()
      \mid r_1:=r_2  & \textrm{statements} \\
    &\mid& \cvar:=\mathsf{newColl}()
      \mid \cvar_1:=\cvar_2
      \mid \ell.\mathsf{add}(r)\\
    &\mid& r:=\ell.\mathsf{rremove}()
      \mid \ell.\mathsf{dremove}(r)
      \mid \ell.\mathsf{clear}()
      \mid \disposeLoop(\ell)\\
    &\mid& x:=\mathsf{new}\ C()
      \mid x_1:=x_2
      \mid \cvar:=\mathsf{this}.\mathsf{f}
      \mid \mathsf{this}.\mathsf{f}:=\cvar\\
    &\mid& \mathsf{call}\ u.\mathsf{close}()
      \mid \cvar_y:=\mathsf{call}\ u.m(\cvar_x)
      \mid s;s
      \mid \mathsf{if}\ (*)\ \mathsf{then}\ s\ \mathsf{else}\ s\\
  \tau &::=& \return\mid\mathsf{return}\ \cvar & \textrm{method returns}\\
  \ell &::=& \cvar\mid\mathsf{this}.\mathsf{f} & \textrm{collection locations}\\
  u &::=& x\mid\mathsf{this} & \textrm{receivers} \\
  q_p,q_r &::=& N\mid O & \textrm{qualifiers: not owned or owned}\\
  a &::=& \epsilon
       \mid \Creates & \textrm{method annotations}
  \end{array}
  \]
\vspace{-1ex}
\caption{Core language.
Metavariables $C$, $m$, and $p$ range over class names, method names, and collection parameters;
$r$, $\cvar$, and $x$ range over resource, collection, and class-object variables.}
\label{fig:core-language-grammar}
\end{figure}

\Cref{fig:core-language-grammar} gives the grammar for the core language.
For simplicity, the language uses separate kinds of variables for resources, collections, and class objects, rather than enforcing their distinctness with a type system.

A program $P$ consists of class declarations $D$ followed by a distinguished \<main> body.
Each class declaration $D$ has one owning collection field $\mathsf{f}$, initialized with a fresh empty
collection; zero or more method declarations $d$;
and a distinguished \<close> method that acts as the class's destructor and
must discharge the resource obligations in $\mathsf{f}$.

A method declaration $d$ has one collection parameter and returns a collection.
A method body $b$ consists of a statement $s$ followed by a terminal return $\tau$.
Every method other than \<close> ends with $\mathsf{return}\ \cvar$,
whereas \<close> and \<main> bodies return no value.

Statements $s$ include resource and collection operations, field operations,
method calls, sequencing, and conditionals. The condition $(*)$
nondeterministically selects either branch. In a call
$\cvar_y:=\mathsf{call}\ u.m(\cvar_x)$, we require $\cvar_x\neq\cvar_y$
to keep calls and overwrites separate; a call that overwrites its argument can
instead use a fresh result variable followed by a collection assignment.

A collection location $\ell$ is either a collection
variable or $\mathsf{this}.\mathsf{f}$, and
a receiver $u$ is either an object variable
or $\mathsf{this}$.
The declaration qualifiers $\mathsf{@}q_p$ and $\mathsf{@}q_r$ range over \QualN and
\QualO, which denote non-owning and owning collection references, respectively.
\Cref{sec:types} defines their meaning in the analysis.
The optional annotation $a$ is \Creates, which records that a call may create a new obligation on
its receiver, e.g., if it mutates the receiver's collection field (see \cref{sec:fields}).

The statement \disposeLoop($\ell$) abstracts a \emph{certified disposal loop} over the
collection at $\ell$. In Java, such a loop may be written as an
enhanced for-loop, an iterator traversal, or another loop shape. The
core language treats all such cases as a single semantic disposal event
that disposes every element of the collection.
\Cref{sec:java-dispose-loop} defines the conditions under which a Java loop is an instance
of \disposeLoop($\ell$).

The statement \<$\ell$.add(r)> denotes insertion into the collection; it transfers
responsibility for the inserted element to the collection.
The statement \<$\ell$.rremove()> denotes a \emph{returning removal}: it removes an element
from the collection and transfers responsibility for that element to the receiving variable.
By contrast, \<$\ell$.dremove(r)> is a \emph{discarding removal}, which
is safe only if $r$'s obligations have already been discharged.
The discarding removal \<$\ell$.clear()> is safe only if all of the
collection's obligations have already been discharged.

The statements $r:=\mathsf{newResource}()$ and $r.\mathsf{close}()$
model individual resource operations handled by the existing Resource Leak
Checker~\cite{KelloggSSE2021}.
We include them to show how responsibility moves
between individual resources and collections; the presented rules
focus on collection-specific behavior.
Object allocation creates an object whose field contains a fresh empty
collection. Constructors, inheritance, dynamic dispatch, exceptions, and
must-call methods other than \<close> are not part of the core model.

\paragraph{Analysis approach.} The analysis formulated in \cref{sec:intra-ownership-inference,sec:inter,sec:fields} verifies that a program written in the core language is \emph{leak-free}.  A program is leak-free if, in any execution, when \<main> completes, every resource allocated by a $\mathsf{newResource}()$ call has been closed, including resources stored in collections and object fields.
The analysis is modular: it checks each method body independently, using only
the declared qualifiers and annotations of the methods it calls.
Hence, our soundness claim is that if the analysis accepts every method body,
including \<main>, then the program is leak-free, assuming that \<main> terminates.
\Cref{sec:soundness} explains why the soundness claim holds,
and \cref{app:proof-sketch} gives the complete static and run-time rules
and a soundness proof sketch.

The analysis establishes leak freedom for collections using the three key ideas from \cref{sec:introduction}.
It tracks a \emph{collective obligation} for each resource collection, indicating whether the elements for which the collection is currently responsible remain to be disposed.
It enforces \emph{exact ownership}: each collection has at most one owning reference,
and only that reference may change the collection's obligation.
Finally, it treats a collective obligation as discharged after a \emph{certified disposal loop}, i.e., the \disposeLoop{} statement of
\cref{fig:core-language-grammar}.

\section{Intraprocedural Analysis}
\label{sec:intra-ownership-inference}

This section presents the abstract state and intraprocedural rules that
infer collection ownership and check for resource leaks.

\subsection{Collection Ownership States}
\label{sec:types}

\begin{figure}[t]
  \centering
  \begin{tikzpicture}[
    every node/.style={inner sep=1.5pt}
  ]
    \node (top) at (0,1.8) {$\top$};
    \node (n) at (-1,0.9) {$N$};
    \node (o) at (1,0.9) {$O$};
    \node (ohat) at (1,0) {$\widehat O$};
    \node (bot) at (0,-0.9) {$\bot$};
    \draw (bot) -- (n) -- (top) -- (o) -- (ohat) -- (bot);
  \end{tikzpicture}
  \caption{Collection ownership state lattice.}
  \label{fig:analysis-state-lattice}
\end{figure}
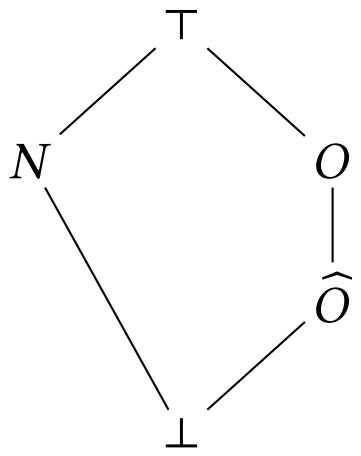

For each collection location $\ell$ (see \cref{fig:core-language-grammar}), our static analysis tracks a corresponding \emph{collection ownership state} at each program point.  \Cref{fig:analysis-state-lattice} gives the lattice for collection ownership states.  The states are defined as follows:
\begin{itemize}
\item $N$ means that the location is \emph{non-owning}; it carries no obligation for its referenced collection, and it cannot perform any obligation-changing mutation on the collection.
\item $O$ means that the location is owning and its collection may have an outstanding collective obligation.
\item $\widehat O$ means that the location is owning and that its collection does \emph{not} have an outstanding collective obligation.
\item $\top$ means the ownership state is unknown, and $\bot$ means the location has not been assigned yet.
\end{itemize}

Only \QualN and \QualO, corresponding to states $N$ and $O$, appear explicitly
in declarations; $\widehat O$ and $\top$ arise during inference.
The least upper bound operator $\sqcup$ is defined by the lattice in \cref{fig:analysis-state-lattice}.

\subsection{Abstract States}
\label{sec:analysis-state}

The analysis tracks abstract states of the form $S=(\Lambda,\Gamma)$.
$\Lambda$ is a set of owning resource variables: if
$r\in\Lambda$, then $r$ is responsible for discharging the obligation of the
resource it denotes. The \emph{ownership environment} $\Gamma$ maps every collection
location to its current collection ownership state; $\bot_{\Gamma}$ maps every location to $\bot$.
At a control-flow merge, abstract states join by union on $\Lambda$ and
pointwise on $\Gamma$ using the lattice of \cref{fig:analysis-state-lattice}:
$(\Lambda_1,\Gamma_1)\sqcup(\Lambda_2,\Gamma_2)=(\Lambda_1\cup\Lambda_2,\Gamma_1\sqcup\Gamma_2)$.

\subsection{Inference Rules}
\label{sec:analysis-transfer}

For intraprocedural analysis, this section considers programs without class declarations, whose only body is
\<main>, so the only collection locations are local collection variables.
\Cref{sec:inter} adds method parameters, and \cref{sec:fields} adds the receiver
field $\mathsf{this}.\mathsf{f}$.
We write $\mu$ for the body being checked: \<main> in this section, and also a
method $C.m$ in later sections. The analysis uses two judgment forms. The
judgment $\mu;S\vdash s\Rightarrow S'$
means that analyzing $s$ from state $S$ in body $\mu$ produces state $S'$.
The judgment $\mu;S\vdash\tau\ \mathsf{ok}$ means that the terminal return
$\tau$ is legal in state $S$, and $\mu;S\vdash b\ \mathsf{ok}$ means that
body $b$ is accepted from state $S$.
We write $\Gamma[\ell\mapsto q]$ for $\Gamma$ updated to map $\ell$ to $q$.

\Cref{fig:analysis-transfer-rules} gives the intraprocedural analysis rules,
grouped by control flow, individual resources, collection operations, and
bodies.
The rules both compute ownership states and reject operations that could
lose resource obligations. Their premises specify when each operation is
permitted; their conclusions describe the resulting abstract state.
The remaining statement forms are covered in \cref{sec:inter,sec:fields},
except $r_1:=r_2$, $x:=\mathsf{new}\ C()$, and $x_1:=x_2$, whose rules appear only in
\cref{app:proof-sketch}. If no rule applies to a statement, the
analysis rejects it and reports an error.

\begin{figure}[t]
  \centering
  \footnotesize
  \def\MathparLineskip{\lineskiplimit=0.5em\lineskip=0.5em plus 0.1em}
  \textbf{Control flow}
  \begin{mathpar}
  \inferrule*[right=T-skip]{
  }{
    \mu;S\vdash\mathsf{skip}\Rightarrow S
  }

  \inferrule*[right=T-seq]{
    \mu;S\vdash s_1\Rightarrow S_1 \\
    \mu;S_1\vdash s_2\Rightarrow S_2
  }{
    \mu;S\vdash s_1;s_2\Rightarrow S_2
  }

  \inferrule*[right=T-if]{
    \mu;S\vdash s_1\Rightarrow S_1 \\
    \mu;S\vdash s_2\Rightarrow S_2
  }{
    \mu;S\vdash
    \mathsf{if}\ (*)\ \mathsf{then}\ s_1\ \mathsf{else}\ s_2
    \Rightarrow S_1\sqcup S_2
  }

  \end{mathpar}
  \textbf{Individual resources}
  \begin{mathpar}
  \inferrule*[right=T-newResource]{
    r\notin\Lambda
  }{
    \mu;(\Lambda,\Gamma)
    \vdash r:=\mathsf{newResource}()
    \Rightarrow(\Lambda\cup\{r\},\Gamma)
  }

  \inferrule*[right=T-closeResource]{
  }{
    \mu;(\Lambda,\Gamma)
    \vdash r.\mathsf{close}()
    \Rightarrow(\Lambda\setminus\{r\},\Gamma)
  }

  \end{mathpar}
  \textbf{Collection operations}
  \begin{mathpar}
  \inferrule*[right=T-newColl]{
    \Gamma(\cvar)\notin\{O,\top\}
  }{
    \mu;(\Lambda,\Gamma)
    \vdash\cvar:=\mathsf{newColl}()
    \Rightarrow(\Lambda,\Gamma[\cvar\mapsto\widehat O])
  }

  \inferrule*[right=T-cassign]{
    \Gamma(\cvar_2)=q \\
    q\in\{N,\widehat O,O\} \\
    \cvar_1\neq\cvar_2 \\
    \Gamma(\cvar_1)\notin\{O,\top\}
  }{
    \mu;(\Lambda,\Gamma)
    \vdash\cvar_1:=\cvar_2
    \Rightarrow
    (\Lambda,\Gamma[\cvar_1\mapsto q][\cvar_2\mapsto N])
  }

  \inferrule*[right=T-addLocal]{
    \Gamma(\cvar)\in\{\widehat O,O\}
  }{
    \mu;(\Lambda,\Gamma)
    \vdash\cvar.\mathsf{add}(r)
    \Rightarrow
    (\Lambda\setminus\{r\},\Gamma[\cvar\mapsto O])
  }

  \inferrule*[right=T-rremove]{
    \Gamma(\cvar)\in\{\widehat O,O\} \\
    r\notin\Lambda
  }{
    \mu;(\Lambda,\Gamma)
    \vdash r:=\cvar.\mathsf{rremove}()
    \Rightarrow(\Lambda\cup\{r\},\Gamma)
  }

  \inferrule*[right=T-dremove]{
    \Gamma(\cvar)=\widehat O
  }{
    \mu;(\Lambda,\Gamma)
    \vdash\cvar.\mathsf{dremove}(r)
    \Rightarrow(\Lambda,\Gamma)
  }

  \inferrule*[right=T-clear]{
    \Gamma(\cvar)=\widehat O
  }{
    \mu;(\Lambda,\Gamma)
    \vdash\cvar.\mathsf{clear}()
    \Rightarrow(\Lambda,\Gamma)
  }

  \\
  \inferrule*[right=T-disposeLoop]{
    \Gamma(\cvar)\in\{\widehat O,O\}
  }{
    \mu;(\Lambda,\Gamma)
    \vdash\disposeLoop(\cvar)
    \Rightarrow
    (\Lambda,\Gamma[\cvar\mapsto\widehat O])
  }

  \end{mathpar}
  \textbf{Bodies and returns}
  \begin{mathpar}
  \inferrule*[right=T-body]{
    \mu;S\vdash s\Rightarrow S' \\
    \mu;S'\vdash\tau\ \mathsf{ok}
  }{
    \mu;S\vdash s;\tau\ \mathsf{ok}
  }

  \inferrule*[right=T-return-main]{
    \Lambda=\emptyset \\
    \forall\cvar.\;
      \Gamma(\cvar)\notin\{O,\top\}
  }{
    \mathsf{main};(\Lambda,\Gamma)
    \vdash\return\ \mathsf{ok}
  }
  \end{mathpar}
  \caption{Intraprocedural analysis rules.}
  \label{fig:analysis-transfer-rules}
\end{figure}

The \textsc{T-skip}, \textsc{T-seq}, and \textsc{T-if} rules are standard.  Rules \textsc{T-newResource} and
\textsc{T-closeResource} record when a resource variable acquires or
discharges responsibility.

Rule \textsc{T-newColl} initializes a freshly created collection as uniquely
owned and obligation-free, represented by state $\widehat O$. Its premise
prevents allocation from overwriting a location that may still account for an
outstanding obligation.

Rule \textsc{T-cassign} transfers both ownership and obligation status from
$\cvar_2$ to $\cvar_1$ to preserve exact ownership after the two variables
become aliases.
After the transfer, the state of $\cvar_2$ becomes $N$, and obligation-changing mutations through $\cvar_2$ are disallowed. The
destination has the same overwrite restriction as in \textsc{T-newColl}.

Rule \textsc{T-addLocal} moves any responsibility for the resource referenced by $r$ to $\cvar$,
and updates $\cvar$'s state to $O$ to record that the collection may now carry a collective obligation.
The operation is disallowed unless $\cvar$ is already in an owning state.
The rule does not require $r\in\Lambda$ because responsibility for the
same resource may be tracked through another alias; the individual-resource
aliasing rules are given in \cref{app:proof-sketch}.

Rule \textsc{T-rremove} adds $r$ to $\Lambda$ to account for the removed
resource and leaves the collection's state unchanged, since the collection may still contain other resources with outstanding obligations.

Rules \textsc{T-dremove} and \textsc{T-clear} leave the abstract state
unchanged, since neither transfers responsibility for the discarded resources.
Both therefore require the collection to be in state $\widehat O$: discarding
resources with outstanding obligations could cause a leak.
For \textsc{T-dremove}, this requirement is conservative: removing a resource whose obligations
have already been discharged is safe. But adding a resource to a collection moves responsibility
for it to the collection, so $\Lambda$ does not show whether the removed resource has since been closed.

Rule \textsc{T-disposeLoop} treats disposal as an atomic collection-level
discharge step: after \disposeLoop($\cvar$), the collection's state is refined
to $\widehat O$.

Rule \textsc{T-body} analyzes the statement part of a body and then checks its
terminal return. Rule \textsc{T-return-main} requires all responsibilities to
be discharged before \<main> returns: $\Lambda$ must be empty, and no collection
variable may remain in state $O$ or $\top$. Otherwise, no rule applies and the
analysis reports a potential leak.

The analysis of \<main> starts in state $(\emptyset,\bot_{\Gamma})$, in which no
resource variable holds responsibility and no collection variable has been assigned yet.
A program without class declarations is accepted when\looseness=-1
\[
  \mathsf{main};(\emptyset,\bot_{\Gamma})
  \vdash b_{\mathsf{main}}\ \mathsf{ok}.
\]

\subsection{Example}
\label{sec:analysis-example}

\begin{figure}[t]
  \centering
  \small
  \setlength{\tabcolsep}{4pt}
  \renewcommand{\arraystretch}{1.15}
  \begin{tabular}{@{}lcl@{}}
    \toprule
    \textbf{Program point} & $\Lambda$ & $\Gamma$ \\
    \midrule
    $\mathsf{\cvar}:=\mathsf{newColl}();$
      & $\emptyset$ & $[\mathsf{\cvar}\mapsto\widehat O]$ \\
    $\mathsf{r}:=\mathsf{newResource}();$
      & $\{\mathsf{r}\}$ & $[\mathsf{\cvar}\mapsto\widehat O]$ \\
    $\mathsf{\cvar}.\mathsf{add}(\mathsf{r});$
      & $\emptyset$ & $[\mathsf{\cvar}\mapsto O]$ \\
    $\disposeLoop(\mathsf{\cvar})$
      & $\emptyset$ & $[\mathsf{\cvar}\mapsto\widehat O]$ \\
    \bottomrule
  \end{tabular}
\caption{Abstract states for a simple \<main> body. States are shown after each
statement.}
\label{fig:analysis-example}
\end{figure}

\Cref{fig:analysis-example} traces the analysis of a \<main> body, starting
from $(\emptyset,\bot_{\Gamma})$. Rule \textsc{T-newColl} sets
$\Gamma(\mathsf{c})$ to $\widehat O$, and rule \textsc{T-newResource} adds
$\mathsf{r}$ to $\Lambda$. Rule \textsc{T-addLocal} then moves responsibility
from $\mathsf{r}$ to the collection and sets $\Gamma(\mathsf{c})$ to $O$, and
rule \textsc{T-disposeLoop} refines $\Gamma(\mathsf{c})$ back to $\widehat O$.
At the terminal return, rule \textsc{T-return-main} accepts, since
$\Lambda=\emptyset$ and $\Gamma(\mathsf{c})=\widehat O$. Without the disposal
loop, $\Gamma(\mathsf{c})$ would remain $O$ and the analysis would report a
potential leak.

\section{Interprocedural Analysis: Calls, Parameters, and Returns}
\label{sec:inter}

Our analysis is modular: it handles method calls using the declared parameter
and return qualifiers at method boundaries. This section explains how calls and
returns transfer ownership, and why these explicit transfer points eliminate
the need for must-alias tracking of collection references.

\subsection{Method Summaries and Ordinary Calls}
\label{sec:inter-ownership-inference}

The method environment $\mathcal M$ records each method. For a method other than \<close>,
\[
  \mathcal M(C,m)=(a,q_p\ p,q_r,b_m),
\]
where $a$ is the method's optional \Creates annotation, $p$ is its parameter,
$q_p$ and $q_r$ are the values of its parameter and return qualifiers, and
$b_m$ is its body.
At a call, the analysis uses the
callee's summary $(a, q_p\ p, q_r)$ rather than reanalyzing its body. We write
$\mathsf{class}(u)=C$ when receiver $u$ has class $C$.
Object allocation $x:=\mathsf{new}\ C()$ leaves the abstract state unchanged,
since the new object's collection field is empty; \cref{sec:fields} discusses
responsibility for objects, and \cref{app:proof-sketch} gives the object rules.\looseness=-1

\Cref{fig:inter-rules} gives the rules for \emph{ordinary calls}, i.e., calls
to methods other than \<close> with $a=\epsilon$, and for method returns
(\cref{sec:inter-checks}). Calls to \<close> and to \emph{annotated} methods
(those with $a=\Creates$, which may create an obligation on the
receiver) are discussed with fields in \cref{sec:fields}.

\begin{figure}[t]
  \centering
  \footnotesize
  \def\MathparLineskip{\lineskiplimit=0.5em\lineskip=0.5em plus 0.1em}
  \textbf{Calls}
  \begin{mathpar}
  \inferrule*[right=T-call-ordinary-N]{
    \mathsf{class}(u)=C \\
    \mathcal M(C,m)=(\epsilon,N\ p,q_r,b_m) \\
    \Gamma(\cvar_y)\notin\{O,\top\}
  }{
    \mu;(\Lambda,\Gamma)
    \vdash \cvar_y:=\mathsf{call}\ u.m(\cvar_x)
    \Rightarrow(\Lambda,\Gamma[\cvar_y\mapsto q_r])
  }

  \inferrule*[right=T-call-ordinary-O]{
    \mathsf{class}(u)=C \\
    \mathcal M(C,m)=(\epsilon,O\ p,q_r,b_m) \\
    \Gamma(\cvar_x)\in\{\widehat O,O\} \\
    \Gamma(\cvar_y)\notin\{O,\top\}
  }{
    \mu;(\Lambda,\Gamma)
    \vdash \cvar_y:=\mathsf{call}\ u.m(\cvar_x)
    \Rightarrow
    (\Lambda,\Gamma[\cvar_x\mapsto N][\cvar_y\mapsto q_r])
  }
  \end{mathpar}
  \textbf{Returns}
  \begin{mathpar}
  \inferrule*[right=T-return-N]{
    \mathcal M(C,m)=(a,q_p\ p,N,b_m) \\
    \Gamma(\cvar)=N \\
    \Lambda=\emptyset \\
    \forall\cvar'.\;
      \Gamma(\cvar')\notin\{O,\top\}
  }{
    C.m;(\Lambda,\Gamma)
    \vdash\mathsf{return}\ \cvar\ \mathsf{ok}
  }

  \inferrule*[right=T-return-O]{
    \mathcal M(C,m)=(a,q_p\ p,O,b_m) \\
    \Gamma(\cvar)\in\{\widehat O,O\} \\
    \Lambda=\emptyset \\
    \forall\cvar'\neq\cvar.\;
      \Gamma(\cvar')\notin\{O,\top\}
  }{
    C.m;(\Lambda,\Gamma)
    \vdash\mathsf{return}\ \cvar\ \mathsf{ok}
  }
  \end{mathpar}
  \caption{Static rules for ordinary calls and method returns.}
  \label{fig:inter-rules}
\end{figure}

Rule \textsc{T-call-ordinary-N} handles an \QualN parameter, which does not take
ownership of its argument: $\cvar_x$ keeps its state. Rule \textsc{T-call-ordinary-O} handles an
\QualO parameter, which takes ownership: the argument must be owning and
becomes $N$. Both rules give the result variable state $q_r$, with the same
overwrite restriction as in \textsc{T-newColl}.
Rule \textsc{T-call-ordinary-O} also accepts an argument in state $\widehat O$,
so the callee may close the collection's elements again. Like
RLC~\cite{KelloggSSE2021}, the analysis checks that every obligation is
discharged but does not prevent double closes.

\subsection{Method Returns}
\label{sec:inter-checks}

Method returns use the judgment $\mu;S\vdash\tau\ \mathsf{ok}$ of
\cref{sec:analysis-transfer}, with rules \textsc{T-return-N} and
\textsc{T-return-O} in \cref{fig:inter-rules}.
Like \textsc{T-return-main}, both rules require $\Lambda$ to be empty and no
other collection variable to remain in state $O$ or $\top$.
Rule \textsc{T-return-N} permits a method with
an \QualN return to return only an $N$ collection. Rule
\textsc{T-return-O} transfers the returned owning collection to the
caller.
Method bodies are checked with rule \textsc{T-body} of
\cref{sec:analysis-transfer}.

A method other than \<close> starts in state
$(\emptyset,\bot_{\Gamma}[p\mapsto q_p])$: no resource variable holds
responsibility, and its parameter is in its declared state. \Cref{sec:fields} adds the
receiver field to this entry state.\looseness=-1

These explicit parameter and return transfers make the analysis modular.
Responsibility moves across a method boundary only at the transfer points
above, so the analysis does not need must-alias sets for collection references.

\subsection{Example}
\label{sec:inter-example}

\begin{figure}[t]
  \centering
  \small
  \setlength{\tabcolsep}{4pt}
  \renewcommand{\arraystretch}{1.15}
  \begin{minipage}[t]{0.48\textwidth}
  \centering
  \textbf{(a) Callee}\par
  $\mathsf{addOne}(\mathsf{@O}\ \mathsf{p})\mathbin{\to}\mathsf{@O}$
  \par\smallskip
  \begin{tabular}{@{\extracolsep{\fill}}lcl@{}}
    \toprule
    \textbf{Program point} & $\Lambda$ & $\Gamma$ \\
    \midrule
    Method entry
      & $\emptyset$ & $[\mathsf{p}\mapsto O]$ \\
    $\mathsf{r}:=\mathsf{newResource}();$
      & $\{\mathsf{r}\}$ & $[\mathsf{p}\mapsto O]$ \\
    $\mathsf{p}.\mathsf{add}(\mathsf{r});$
      & $\emptyset$ & $[\mathsf{p}\mapsto O]$ \\
    $\mathsf{return}\ \mathsf{p}$ (before return)
      & $\emptyset$ & $[\mathsf{p}\mapsto O]$ \\
    \bottomrule
  \end{tabular}
  \end{minipage}\hfill
  \begin{minipage}[t]{0.48\textwidth}
  \centering
  \textbf{(b) Caller}\par
  \vphantom{$\mathsf{addOne}(\mathsf{@O}\ \mathsf{p})\mathbin{\to}\mathsf{@O}$}
  \par\smallskip
  \begin{tabular}{@{\extracolsep{\fill}}lcl@{}}
    \toprule
    \textbf{Program point} & $\Lambda$ & $\Gamma$ \\
    \midrule
    $\mathsf{x}:=\mathsf{new}\ \mathsf{C}();$
      & $\emptyset$ & $\bot_{\Gamma}$ \\
    $\mathsf{c}_1:=\mathsf{newColl}();$
      & $\emptyset$ & $[\mathsf{c}_1\mapsto\widehat O]$ \\
    $\mathsf{c}_2:=\mathsf{call}\ \mathsf{x}.\mathsf{addOne}(\mathsf{c}_1);$
      & $\emptyset$ & $[\mathsf{c}_1\mapsto N,\mathsf{c}_2\mapsto O]$ \\
    $\disposeLoop(\mathsf{c}_2)$
      & $\emptyset$ & $[\mathsf{c}_1\mapsto N,\mathsf{c}_2\mapsto\widehat O]$ \\
    \bottomrule
  \end{tabular}
  \end{minipage}
  \caption{Abstract states for a call to a method with an \QualO parameter and an
    \QualO return. States are shown after each statement, and for the callee also
    at method entry and at its return.}
  \label{fig:inter-example}
\end{figure}

\Cref{fig:inter-example} traces a call to a method with an \QualO parameter and
an \QualO return.
The callee $\mathsf{addOne}$ starts in state
$(\emptyset,\bot_{\Gamma}[\mathsf{p}\mapsto O])$. Rule \textsc{T-newResource}
adds $\mathsf{r}$ to $\Lambda$, rule \textsc{T-addLocal} moves responsibility
from $\mathsf{r}$ to $\mathsf{p}$, and rule \textsc{T-return-O} accepts the
return of $\mathsf{p}$, since $\Lambda=\emptyset$ and $\mathsf{p}$ is owning. In
the caller, allocating $\mathsf{x}$ leaves the state unchanged, and rule
\textsc{T-newColl} sets $\Gamma(\mathsf{c}_1)$ to $\widehat O$. At the call, rule
\textsc{T-call-ordinary-O} sets $\Gamma(\mathsf{c}_1)$ to $N$ and
$\Gamma(\mathsf{c}_2)$ to the declared return state $O$: ownership moves into
$\mathsf{addOne}$ through $\mathsf{p}$ and back to the caller through
$\mathsf{c}_2$. Rule \textsc{T-disposeLoop} then refines $\Gamma(\mathsf{c}_2)$
back to $\widehat O$, so the caller ends with no outstanding responsibility.

\section{Collection Fields and Object Lifetimes}
\label{sec:fields}

Resource collections are often stored in object fields; for example, a
server object may store its active connections in a list field
(\cref{fig:java-field-lifecycle}). A field's collective
obligation then belongs to the enclosing object rather than to a single method
body. This section extends the reasoning of
\cref{sec:intra-ownership-inference,sec:inter} to collection fields.

The abstract state remains $S=(\Lambda,\Gamma)$. The collection locations now
also include the receiver field $\mathsf{this}.\mathsf{f}$, and $\Lambda$ may also
contain object variables: if $x\in\Lambda$, then the current body must call $x.\mathsf{close}()$, which in turn must dispose the resources in $x$'s resource-collection field.
An object variable enters $\Lambda$ through an annotated call
(\cref{sec:fields-receiver}). The joins and the analysis
judgment are unchanged. Thus, the $\Lambda=\emptyset$ premises in the return
rules of \cref{sec:analysis-transfer,sec:inter-checks} also require all object responsibilities to
have been discharged.

\subsection{Ownership Transfer Through Fields}
\label{sec:fields-owning}
\label{sec:fields-transfer}

\Cref{fig:field-rules} gives the rules of this section, grouped by field operations, annotated calls, calls to \<close>, and the return from \<close>. Each class in the core language has exactly one owning collection field $\mathsf{f}$.
Responsibility for its collective obligation remains with the enclosing object
until the object's \<close> method discharges the field. A method other than \<close> may therefore
return while $\mathsf{this}.\mathsf{f}$ remains in state $O$.

\begin{figure}[t]
  \centering
  \footnotesize
  \def\MathparLineskip{\lineskiplimit=0.45em\lineskip=0.45em plus 0.1em}
  \textbf{Field operations}
  \begin{mathpar}
  \inferrule*[right=T-fieldRead]{
    \Gamma(\cvar)\notin\{O,\top\}
  }{
    C.m;(\Lambda,\Gamma)
    \vdash\cvar:=\mathsf{this}.\mathsf{f}
    \Rightarrow(\Lambda,\Gamma[\cvar\mapsto N])
  }

  \inferrule*[right=T-fieldWrite-no-obligation]{
    \Gamma(\mathsf{this}.\mathsf{f})=\widehat O \\
    \Gamma(\cvar)=\widehat O
  }{
    C.m;(\Lambda,\Gamma)
    \vdash\mathsf{this}.\mathsf{f}:=\cvar
    \Rightarrow
    (\Lambda,
     \Gamma[\mathsf{this}.\mathsf{f}\mapsto\widehat O][\cvar\mapsto N])
  }

  \inferrule*[right=T-fieldWrite-obligated]{
    \mathcal M(C,m)=
      (\Creates,q_p\ p,q_r,b_m) \\
    \Gamma(\mathsf{this}.\mathsf{f})=\widehat O \\
    \Gamma(\cvar)=O
  }{
    C.m;(\Lambda,\Gamma)
    \vdash\mathsf{this}.\mathsf{f}:=\cvar
    \Rightarrow
    (\Lambda,
     \Gamma[\mathsf{this}.\mathsf{f}\mapsto O][\cvar\mapsto N])
  }

  \inferrule*[right=T-addField]{
    \mathcal M(C,m)=
      (\Creates,q_p\ p,q_r,b_m) \\
    \Gamma(\mathsf{this}.\mathsf{f})\in\{\widehat O,O\}
  }{
    C.m;(\Lambda,\Gamma)
    \vdash\mathsf{this}.\mathsf{f}.\mathsf{add}(r)
    \Rightarrow
    (\Lambda\setminus\{r\},
     \Gamma[\mathsf{this}.\mathsf{f}\mapsto O])
  }
  \end{mathpar}
  \textbf{Annotated calls}
  \begin{mathpar}
  \inferrule*[right=T-call-x-creates-N]{
    \mathsf{class}(x)=C \\
    \mathcal M(C,n)=
      (\Creates,N\ p,q_r,b_n) \\
    \Gamma(\cvar_y)\notin\{O,\top\}
  }{
    \mu;(\Lambda,\Gamma)
    \vdash \cvar_y:=\mathsf{call}\ x.n(\cvar_x)
    \Rightarrow
    (\Lambda\cup\{x\},\Gamma[\cvar_y\mapsto q_r])
  }

  \inferrule*[right=T-call-x-creates-O]{
    \mathsf{class}(x)=C \\
    \mathcal M(C,n)=
      (\Creates,O\ p,q_r,b_n) \\
    \Gamma(\cvar_x)\in\{\widehat O,O\} \\
    \Gamma(\cvar_y)\notin\{O,\top\}
  }{
    \mu;(\Lambda,\Gamma)
    \vdash \cvar_y:=\mathsf{call}\ x.n(\cvar_x)
    \Rightarrow
    (\Lambda\cup\{x\},
     \Gamma[\cvar_x\mapsto N][\cvar_y\mapsto q_r])
  }

  \inferrule*[right=T-call-this-creates-N]{
    \mathcal M(C,m)=
      (\Creates,q'_p\ p',q'_r,b_m) \\
    \mathcal M(C,n)=
      (\Creates,N\ p,q_r,b_n) \\
    \Gamma(\cvar_y)\notin\{O,\top\}
  }{
    C.m;(\Lambda,\Gamma)
    \vdash \cvar_y:=\mathsf{call}\ \mathsf{this}.n(\cvar_x)
    \Rightarrow
    (\Lambda,\Gamma[\cvar_y\mapsto q_r]
                   [\mathsf{this}.\mathsf{f}\mapsto O])
  }

  \inferrule*[right=T-call-this-creates-O]{
    \mathcal M(C,m)=
      (\Creates,q'_p\ p',q'_r,b_m) \\
    \mathcal M(C,n)=
      (\Creates,O\ p,q_r,b_n) \\
    \Gamma(\cvar_x)\in\{\widehat O,O\} \\
    \Gamma(\cvar_y)\notin\{O,\top\}
  }{
    C.m;(\Lambda,\Gamma)
    \vdash \cvar_y:=\mathsf{call}\ \mathsf{this}.n(\cvar_x)
    \Rightarrow
    (\Lambda,\Gamma[\cvar_x\mapsto N]
                   [\cvar_y\mapsto q_r]
                   [\mathsf{this}.\mathsf{f}\mapsto O])
  }
  \end{mathpar}
  \textbf{Calls to \<close>}
  \begin{mathpar}
  \inferrule*[right=T-call-x-close]{
    \mathsf{class}(x)=C
  }{
    \mu;(\Lambda,\Gamma)
    \vdash \mathsf{call}\ x.\mathsf{close}()
    \Rightarrow(\Lambda\setminus\{x\},\Gamma)
  }

  \inferrule*[right=T-call-this-close]{
  }{
    C.m;(\Lambda,\Gamma)
    \vdash \mathsf{call}\ \mathsf{this}.\mathsf{close}()
    \Rightarrow
    (\Lambda,\Gamma[\mathsf{this}.\mathsf{f}\mapsto\widehat O])
  }
  \end{mathpar}
  \textbf{Return from \<close>}
  \begin{mathpar}
  \inferrule*[right=T-return-close]{
    \Lambda=\emptyset \\
    \forall\cvar.\;
      \Gamma(\cvar)\notin\{O,\top\} \\
    \Gamma(\mathsf{this}.\mathsf{f})=\widehat O
  }{
    C.\mathsf{close};(\Lambda,\Gamma)
    \vdash\return\ \mathsf{ok}
  }
  \end{mathpar}
  \caption{Static rules for collection fields, annotated calls, and \<close>.}
  \label{fig:field-rules}
\end{figure}

Rule \textsc{T-fieldRead} gives the local an $N$ alias, so reading the field
does not transfer ownership out of the enclosing object. Rules
\textsc{T-fieldWrite-no-obligation} and \textsc{T-fieldWrite-obligated} move
ownership into the field and change the source variable to $N$. Both
require the old field to be in state $\widehat O$, so a write cannot drop an
outstanding obligation. Storing an $\widehat O$ collection introduces no new
obligation; storing an $O$ collection requires the current method to be
annotated \Creates (\cref{sec:fields-receiver} explains why) and sets the
field to $O$.

Rule \textsc{T-addField} transfers any responsibility held by $r$ to the field
and sets the field to $O$; like \textsc{T-fieldWrite-obligated}, it requires
the \Creates annotation. Recording state $O$ also prevents the field from being
overwritten later in the method.

The rules for returning removals, discarding removals, \<clear>, and certified
disposal from \cref{sec:intra-ownership-inference} also apply
directly to $\mathsf{this}.\mathsf{f}$, with the same state requirements and updates.
The full forms appear in \cref{app:proof-sketch}. A certified disposal loop for
a field must operate directly on the field, not through the $N$ alias produced
by a field read.
An implementation could track must-aliases of $\mathsf{this}.\mathsf{f}$ to
relax this restriction.
Because a field read produces an $N$ alias, the field cannot be passed to an
\QualO parameter or returned from a method with an \QualO return qualifier. Thus,
responsibility does not move out of the enclosing object through a local alias.

\subsection{Obligations of the Enclosing Object}
\label{sec:fields-receiver}

Each object's field $\mathsf{f}$ may hold resources with outstanding
obligations, which the object's \<close> method disposes. A method that adds a
resource to $\mathsf{this}.\mathsf{f}$, or stores an $O$ collection there,
therefore gives the enclosing object new obligations. Because a caller does not
see the callee's body, such a method must be annotated \Creates, which tells its
callers that they must close the object after the call. If the caller is not
yet responsible for closing the object, as for a newly allocated or already
closed one, an annotated call creates the obligation to close it; otherwise,
the call refreshes the existing obligation to include the newly added resources.

In \cref{fig:field-rules}, rules \textsc{T-call-x-creates-N} and
\textsc{T-call-x-creates-O} record the obligation to close $x$ by adding $x$ to
$\Lambda$. For a call on $\mathsf{this}$, rules \textsc{T-call-this-creates-N} and
\textsc{T-call-this-creates-O} instead set $\mathsf{this}.\mathsf{f}$
to $O$; they apply only inside another annotated method, whose own caller must
then close the object. In all other respects, these rules treat the parameter and result as in
\cref{fig:inter-rules}. Calls to \<close> discharge the obligation:
rule \textsc{T-call-x-close} removes $x$ from $\Lambda$, and rule
\textsc{T-call-this-close} sets $\mathsf{this}.\mathsf{f}$ to $\widehat O$.
Repeated calls to \<close> are permitted.

\subsection{Method Entry and the Field Destructor}
\label{sec:fields-checks}

Each method body is checked once, independently of its callers. A method other
than \<close> starts with an empty $\Lambda$, its parameter in its declared
state, and its field in state $O$. The \<close> method also starts with the
field in state $O$:
\[
\begin{array}{rcl}
\mathcal M(C,m)=(a,q_p\ p,q_r,b_m)
&\Longrightarrow&
C.m;(\emptyset,\bot_{\Gamma}[p\mapsto q_p][\mathsf{this}.\mathsf{f}\mapsto O])
\vdash b_m\ \mathsf{ok},\\
\mathcal M(C,\mathsf{close})=b_{\mathsf{close}}
&\Longrightarrow&
C.\mathsf{close};
(\emptyset,\bot_{\Gamma}[\mathsf{this}.\mathsf{f}\mapsto O])
\vdash b_{\mathsf{close}}\ \mathsf{ok}.
\end{array}
\]
The field starts in state $O$ because it may already have an outstanding
obligation when the method is called.
Methods other than \<close> may return while their field remains in state $O$,
but \<close> must discharge that obligation. Like \textsc{T-return-main}, rule
\textsc{T-return-close} requires $\Lambda$ to be empty and no collection
variable to remain in state $O$ or $\top$; in addition, the field must be in
state $\widehat O$. Together with the rules above, this ensures that accepted
method bodies do not drop a local, object, or field responsibility.

\section{Soundness of the Core Model}
\label{sec:soundness}

The soundness argument relates outstanding must-call obligations to the
abstract state $(\Lambda,\Gamma)$. Each obligation is accounted for by a
resource variable in $\Lambda$, by a collection location in state $O$ or $\top$,
or by an object variable in $\Lambda$ whose field contains the resource. During
a call, these responsibilities may lie with the caller or the
callee.
A collection in state $\widehat O$ has no outstanding collective obligation,
and each run-time collection has at most one owning location.

The proof sketch in \cref{app:proof-sketch} shows that the static rules preserve these properties. Allocation
records each new obligation. Insertion and returning removal account for
obligations as resources move into or out of collections. Discarding removals
require state $\widehat O$, as does the old field in a field write. Certified
disposal establishes that state. Collection ownership transfers do not create
a second owner, and overwrite checks prevent loss of responsibility.

The initial abstract state $(\emptyset,\bot_{\Gamma})$ satisfies these
properties, since execution starts with no obligations.
When \<main> returns, rule \textsc{T-return-main} ensures that
$\Lambda$ is empty and no collection variable is in state $O$ or $\top$.
Since \<main> has neither a receiver nor a caller, no outstanding obligation
can remain. This establishes the soundness claim stated in \cref{sec:model}.

\section{From the Core Language to Java}
\label{sec:java}

This section explains how the constructs of the core language
(\crefrange{sec:model}{sec:soundness}) correspond to Java.

\subsection{Resource Collections and Arrays}
\label{sec:java-identification}

A Java type is a resource-collection type when it is a subtype of
\<Iterable<T>> and its declared element type \<T> may carry a non-empty
must-call obligation. Similarly, a one-dimensional array \<T[]> is a resource-array type
when its component type \<T> may carry a non-empty must-call obligation.
For example, \<List<Socket>> is a resource collection and \<Socket[]> is
a resource array.

Resource collections and resource arrays both correspond to the core
language's collection abstraction, so we use \emph{resource collection} for
both and name arrays only where they are handled differently. Fresh allocations such as
\<new ArrayList()> and \<new Socket[n]> correspond to $\mathsf{newColl}()$.\looseness=-1

\subsection{Specifications and Method Overriding}
\label{sec:java-specs}
In Java, the collection-ownership qualifiers \NotOwningCollection and
\OwningCollection represent the core qualifiers \QualN and \QualO.
Formal parameters default to \NotOwningCollection, while return types and instance fields default
to \OwningCollection. Programmers write a qualifier when the default does not express the
intended ownership.

Similarly, the core annotation \Creates is written
\<@CreatesMustCallFor("this")>. A class's \MustCall method plays the role of
the core language's \<close> method: if annotated \CollectionFieldDestructor
for an owning field, it must discharge that field's collective obligation.
For clarity, we describe a single \MustCall method; \Acrylic supports several.
\Cref{sec:java-fields} describes both annotations in detail.

For resource-collection parameters and returns, an
overriding method must use the same collection-ownership qualifiers as the
overridden method. For example, an \OwningCollection parameter cannot become
\NotOwningCollection in an override, and a \NotOwningCollection return cannot
become \OwningCollection. An override also cannot introduce
\CreatesMustCallFor\<("this")> when the overridden method lacks it, and an
override of a \CollectionFieldDestructor method must still discharge the
field's collective obligation. These requirements preserve the specifications
assumed at call sites under dynamic dispatch; \Acrylic reports an error when an
override violates them.

\subsection{Certified Disposal Loops}
\label{sec:java-dispose-loop}

Java has no primitive operation corresponding to
\disposeLoop\ in the core language. Instead, \Acrylic certifies certain Java loops as disposal loops. A loop is certified when
it iterates over every element of a resource collection and invokes the \MustCall method of the element type on each element.
At the exit of a certified loop, our analysis applies the effect of
\disposeLoop\ on the corresponding collection reference, refining an owning collection to $\widehat O$.

\Acrylic recognizes enhanced \<for> loops,
canonical indexed loops over lists and arrays, iterator-based \<while> loops,
and \<while> loops that repeatedly remove elements using operations such as
\<Queue.poll>. It also recognizes \<forEach> calls on resource collections
when the argument is an inline, one-parameter lambda.
For each candidate loop, \Acrylic identifies the resource collection and its
iterated element. It then analyzes the loop's control-flow graph (CFG), using
Called-Methods facts (\cref{sec:bg-intra}) to check that the element's
\MustCall method is invoked on every path through the loop body, including
exceptional paths. This method may
be invoked directly or through a helper method whose \Calls specification
guarantees it. A loop that may leave the collection only partially
processed is not certified; for example, a \<break> or \<return> that can
exit the loop early prevents certification.

\subsection{Exception Handling}\label{sec:exception-handling}

\Acrylic follows the same exception model as RLC for reasoning about whether an exception may cause a loop to exit early or a method to exit with an outstanding collective obligation.
Checker Framework CFGs soundly model all possible exceptional control flow.  In most cases, an exceptional path that can lead to an early loop exit, such as an uncaught \<IOException> from a \<close()> call, prevents certification.  If the exception is caught within
the loop body and iteration continues, certification can still succeed.
\Acrylic ignores any exception type present in a configurable list that is shared with RLC.  By default, this list includes unrecoverable \<Error> types (e.g., \<OutOfMemoryError>) and exception types that other Checker Framework checkers can prevent.  For example, \<NullPointerException> is ignored by default, since the Checker Framework's Nullness Checker can soundly prevent it.  Sound modeling of every language-level exception type leads to many spurious warnings and makes \Acrylic unusable, since most Java statements may throw some exception (e.g., any dereference may throw a \<NullPointerException>).
For practicality, the default list of ignored exception types also includes \<RuntimeException> and \<Error>, as any method call may throw such an exception.  Hence, \Acrylic certifies the loop of
\cref{fig:overview-field}: the loop body catches the \<IOException> from \<close()>, and its (implicit) calls to \<Iterator>'s \<hasNext> and \<next> can throw only ignored exceptions (which could only occur for a broken \<Iterator> implementation).

A user can modify or disable the list of ignored exception types; our experimental evaluation used the default list.

\subsection{Owning Collection Fields}
\label{sec:java-fields}

Here we explain how the field discipline of \cref{sec:fields} applies
to Java. As in the core language, where a method can access only its own
object's field, \Acrylic reports an error if an owning collection field is
accessed through a receiver other than \<this> or \<super>.

The core language of \cref{sec:model} has no constructors: there, a newly allocated object's field holds a fresh empty collection.
For Java, \Acrylic analyzes a class's initializer expressions and blocks starting with each owning collection field in state $\bot$ (not yet assigned),
and uses the resulting state ($\bot$ if there are no initializers) as the start state of each constructor.
Starting in $\bot$ rather than $O$ allows constructors to initialize these fields; starting in $O$ would reject these writes as possible overwrites that drop an outstanding obligation.
Initializing the field with a fresh empty collection puts it in state
$\widehat O$, as allocation does in the core language.
Inherited fields start in state $O$, since the superclass constructor may already have given them an obligation.
Every other method starts with the fields in state $O$, as in \cref{sec:fields-checks}.
As in the core language, a method that assigns an owning collection to the
field or adds a resource to it must be annotated \CreatesMustCallFor\<("this")>.
Initializers and constructors are exempt: unlike in the core language,
allocating a Java object whose class has a \MustCall method already creates the obligation to close it.

The enclosing class's \MustCall specification names its disposal method.
A \CollectionFieldDestructor annotation on that method names the
owning fields it disposes, and our analysis checks that the method disposes
each field's elements using a certified disposal loop.
\Cref{fig:java-field-lifecycle} gives an example.

\begin{figure}[t]
\begin{lstlisting}[basicstyle=\scriptsize\ttfamily,escapechar=|]
class ConnectionPool implements Closeable {
  private final List<Socket> sockets = new ArrayList<>();

  @CreatesMustCallFor("this")
  void add(@Owning Socket s) {
    sockets.add(s);
  }

  @Override
  @CollectionFieldDestructor("sockets")
  public void close() {
    for (Socket s : sockets) {
      try {
        s.close();
      } catch (IOException e) {
        // log and continue
      }
    }
  }
}
\end{lstlisting}
\caption{Java code that uses an owning resource-collection field.
}
\label{fig:java-field-lifecycle}
\end{figure}

\subsection{Collection Operations}
\label{sec:java-apis}

We manually mapped common Java collection operations to the
collection statements of the core language (\cref{sec:model}).
Operations that may insert an element, such as \<add()>,
\<addAll()>, \<offer()>, and \<push()>, correspond to \textsf{add}; for arrays,
so does storing a resource in an element. Operations that remove and
return an element, such as \<remove(int)>, \<poll()>, and \<pop()>, correspond
to \textsf{rremove}. Operations that remove elements without returning them,
such as \<remove(Object)> and \<clear()>, correspond to the discarding removals
\textsf{dremove} and \textsf{clear}.

Most other collection operations are non-mutating reads and have no
counterpart in the core language.
These include enhanced-\<for> iteration, \<iterator()>, and
inspection operations such as \<get(int)> and \<peek()>. A traversal that is
certified as a disposal loop has the effect of \disposeLoop{}
(\cref{sec:java-dispose-loop}).

\subsection{Unsupported Java Patterns}
\label{sec:java-restrictions}

As in the core language (\cref{sec:fields-transfer}), an owning collection field must
be disposed by a loop that \emph{directly} accesses the field. For example,
passing the field to a utility method that disposes a collection is not
supported. We plan to support such utility methods in future work.

\Acrylic does not track ownership of individual elements through iterators. It
therefore permits \<Iterator.remove()> only when the iterated collection is in
state $\widehat O$, as for \textsf{dremove}. This rejects safe patterns that dispose an
element returned by \<next()> before removing it through the iterator.

\Acrylic also disallows static resource-collection fields, just as RLC disallows
static resource fields. It does not support maps, nested collections, or
multi-dimensional arrays. Disposal through a recursive method instead of a loop
is also not supported.

\section{Implementation}
\label{sec:implementation}

\Acrylic is built on the Checker Framework, version \CFVersion{}, and extends RLC.
\Acrylic consists of \LoCCmp{} lines of non-comment, non-blank Java code, including
annotations for modeling JDK collection APIs.
The implementation is provided in anonymized form as supplementary material
for this submission and will be released as open source.

\Acrylic extends RLC's analyses (\cref{sec:bg-intra}) with a collection-ownership
subchecker and the disposal-loop analysis of \cref{sec:java-dispose-loop}, both of which use
information computed by the Must-Call and Called-Methods analyses. The
subchecker implements the ownership states of \cref{sec:types}: type checking
enforces the collection-ownership rules of \crefrange{sec:intra-ownership-inference}{sec:fields},
while flow-sensitive type inference~\cite{PapiACPE2008} updates ownership states after ownership
transfers and changes in obligations.
\Acrylic also applies the must-call consistency check to the collective
obligations of owning collections.

\section{Dataset Construction and Ground-Truth Labeling}
\label{sec:dataset}

Code that manages collections of resources may occupy only a small fraction of a Java project.
To focus our evaluation on this code, we
constructed a dataset of 100 minimized Java programs derived from open-source repositories.
Because \Acrylic{} is modular, we can analyze selected methods and classes using specifications
that describe their interactions with the surrounding code. Minimization makes these programs
manageable for manual inspection, ground-truth labeling, and examination of the analysis results.  \Cref{sec:rlc-comparison} describes project-level studies that complement this focused evaluation.

\subsection{Mining and Reduction}
\label{sec:dataset-mining}

We examined GitHub repositories primarily written in Java and updated on or after
January 1, 2015, in decreasing order of star count.
For each repository, we searched Java source files using
textual pattern matching for generic types of the form \<$C$<$R$>>.
We matched $C$ against names of JDK \<java.util> collection types and $R$
against resource type names obtained from the JDK's \<AutoCloseable>
documentation. The search compared names as written in the source, so a
matching name could also refer to a project-defined type. We call each matching source
location, such as one containing \<List<InputStream>>, a \emph{candidate site}.
We continued until 500 repositories contained at least one candidate site, yielding 3,007
candidate sites in total.

To construct small programs suitable for inspection and labeling, we used
Specimin~\cite{NguyenIWLK2025}, a Java program-reduction tool.
Given a repository's source code and a set of declarations to preserve,
Specimin attempts to produce a smaller Java program retaining those
declarations, including the bodies of selected methods and constructors.
It removes unrelated project code and can generate simplified declarations,
or stubs, to stand in for dependencies.
We call the resulting code a \emph{reduced program}.
A reduced program may contain multiple Java source files; it may not be
executable end to end, since stubs stand in for its dependencies.

We used an extractor based on JavaParser~\cite{JavaParser} to identify the declarations to preserve
for candidate sites. For a site in a field declaration, we selected the field
and the methods and constructors of its class that reference it.
For a site in a local-variable or formal-parameter declaration, we selected
its enclosing method or constructor. Candidate sites in other contexts, such as
comments, return types, or casts, were not used as independent inputs to reduction.
Sites for which we could not construct the required inputs were excluded.

We grouped candidate sites in the same Java file and source root within
a repository, supplying their combined declarations to Specimin in a single
reduction attempt. In total, we constructed inputs for 2,139 candidate sites from
461 repositories and performed 1,391 reduction attempts.
Of these attempts, 941 produced reduced programs and 450 failed during reduction.
Of the 941 reduced programs,
606 compiled successfully and 335 failed compilation.
We investigate potential selection bias from the tool and compilation failures in \cref{sec:eval-attrition}.

\subsection{Filtering and Sampling}
\label{sec:dataset-sampling}

We did not exclude test code during mining or reduction, since those stages were designed for high recall.
After compilation, we excluded reduced programs whose candidate sites
came from files in test directories. This removed 206 reduced programs, leaving 400 from 266 repositories.

We sampled the surviving reduced programs in random order and manually inspected
their collection usage.
We discarded a reduced program if its candidate sites did not correspond
to an identifiable collection usage pattern involving JDK resource types,
such as resources being stored in the collection with an intended disposal point.
We retained at most one program per repository and continued until we had
100 programs, making selection and substitution decisions without consulting
\Acrylic's output.
We refer to these selected programs as \emph{benchmarks}.

We fixed the final dataset size at 100 to keep manual labeling and qualitative analysis manageable while
still spanning a broad range of independently developed repositories.
\Cref{tab:dataset-pipeline} summarizes the construction pipeline.

\begin{table}[t]
\centering
\small
\begin{tabular}{lrrrr}
\toprule
Stage & Repositories & Candidate sites
  & Reduction attempts
  & Reduced programs \\
\midrule
Candidate sites identified    & 500 & 3,007 & --    & --  \\
Grouped inputs to Specimin            & 461 & 2,139 & 1,391 & --  \\
Reduced programs produced    & 388 & 1,401 & --    & 941 \\
After successful compilation & 302 &   837 & --    & 606 \\
After excluding test code    & 266 &   602 & --    & 400 \\
Selected benchmarks          & 100 &   116 & --    & 100 \\
\bottomrule
\end{tabular}
\caption{Dataset construction. Repository counts are distinct repositories
at each stage. For rows reporting reduced programs, the candidate-site column
counts the original sites supplied to Specimin.}
\label{tab:dataset-pipeline}
\end{table}

\subsection{Ground-Truth Labeling}
\label{sec:dataset-labeling}
For each benchmark, we manually assigned a binary ground-truth label indicating whether
it contains a resource leak relative to its intended lifecycle.
Labels were assigned by inspecting the reduced code, which may not be executable (\cref{sec:dataset-mining}).

\begin{itemize}
  \item \textbf{Leak:} there exists an execution path on which at least one resource in
  the collection usage under study is not disposed when required.
\item \textbf{No leak:} no such execution path exists.
\end{itemize}

The second author labeled all benchmarks, and one other author independently labeled each benchmark.
Initial raw agreement, the fraction of benchmarks to which both labelers
initially assigned the same label, was 78\%.
Disagreements and ambiguous cases were resolved through discussion.
To avoid confirmation bias, labeling was performed without access to \Acrylic's outputs.

We first attempted to label each benchmark using only its reduced program.
If at least one labeler believed that the reduced program did not preserve enough information
to support a reliable decision, we reduced that benchmark again from the original program,
preserving a larger set of declarations, and repeated until we could
label every benchmark. This re-reduction was necessary for 19 benchmarks.

The final dataset contains 100 benchmarks: 40 labeled \textbf{Leak} and 60 labeled \textbf{No leak}.

\section{Evaluation}
\label{sec:evaluation}

We evaluated \Acrylic on the \EvalBenchTotal{} benchmarks described in \cref{sec:dataset}.
We also checked for selection bias using cases recovered from reduction and
compilation failures, and compared \Acrylic with RLC on four open-source projects.
We used JDK~21 for all experiments.

\subsection{Research Questions}
\label{sec:eval-rqs}

We study four questions:

\begin{itemize}
  \item \textbf{RQ1 (Detection performance).}
  How well does \Acrylic distinguish leak vs.\ no-leak benchmarks?
  \item \textbf{RQ2 (Repair effectiveness).}
  For leaky benchmarks, how often does a
  manual repair eliminate
  \Acrylic's report, and how often does a report persist even after the underlying leak is repaired?
  \item \textbf{RQ3 (Error analysis and verification blockers).}
  What analysis limitations explain false positives on leak-free programs?
  \item \textbf{RQ4 (Comparison with RLC).}
  How do the reports produced by \Acrylic{} and RLC differ on full Java projects?
\end{itemize}

\subsection{Evaluation Protocol}
\label{sec:eval-protocol}

We ran \Acrylic on each unannotated benchmark and added annotations that specify
the intended ownership and lifecycle, rerunning it until the remaining warnings
could not be addressed with annotations.
Our results are based on these remaining warnings.

We treat a benchmark as \emph{reported} if \Acrylic emits at least one warning
concerning the resource-collection usage under study, including
warnings about its ownership and lifecycle annotations, and as \emph{report-free} otherwise.
Each benchmark contributed one outcome, regardless of the number of
candidate sites or warnings it contained.

For RQ1, we compared these outcomes with the manually assigned ground-truth
labels from \cref{sec:dataset-labeling}. A reported benchmark labeled
\textbf{Leak} is a true positive (TP), and a report-free one is a false negative (FN).
A reported benchmark labeled \textbf{No leak} is a false positive (FP),
and a report-free one is a true negative (TN).
We report precision (the fraction of reported benchmarks labeled
\textbf{Leak}), recall (the fraction of \textbf{Leak} benchmarks reported),
accuracy (the fraction of benchmarks classified correctly), and
false-positive rate (the fraction of \textbf{No leak} benchmarks reported).

For RQ2, we attempted a repair for each benchmark labeled \textbf{Leak}. These repairs
are intended to be acceptable to developers: they repair the resource-management bug
without changing the intended lifetime semantics. In a few cases, reaching a report-free
outcome also requires a semantics-preserving refactoring that makes the disposal structure
explicit in a form \Acrylic can certify. After applying the repairs, we reran \Acrylic and classified each
result as either \emph{FTN} (``Fixed True Negative'', report-free after the fix) or
\emph{FFP} (``Fixed False Positive'', fixed but still reported).

\subsection{Results}
\label{sec:eval-results}

We report detection and repair results on the \EvalBenchTotal{} benchmarks
and examine the limitations responsible for reports on leak-free and
repaired programs.

\subsubsection{RQ1: Detection Performance}
\label{sec:rq1-detection}

RQ1 asks whether \Acrylic can distinguish leaky from leak-free resource-collection code.
\Cref{tab:eval-cm} reports the confusion matrix for the
\EvalBenchScored{} benchmarks.
\Acrylic achieves precision \EvalPrecision{}, recall \EvalRecall{}, accuracy
\EvalAccuracy{}, and a false-positive rate of \EvalFPRate{} on the benchmarks, whose leak prevalence is
\EvalLeakPrevalence{}. \Acrylic reports on every leaky benchmark in this
set, with no false negatives.

\begin{table}[!t]
  \centering
  \small
  \begin{tabular}{lrrr}
    \toprule
     & \textbf{Report-free} & \textbf{Reported} & \textbf{Total} \\
    \midrule
    \textbf{No leak} & \EvalTN{} & \EvalFP{} & \EvalBenchNoLeak{} \\
    \textbf{Leak}    & \EvalFN{} & \EvalTP{} & \EvalBenchLeak{} \\
    \midrule
    \textbf{Total}   & \EvalVerifiedTotal{} & \EvalViolationTotal{} & \EvalTotal{} \\
    \bottomrule
  \end{tabular}
  \caption{Detection performance on the \EvalBenchTotal{} benchmarks.
Rows indicate the ground-truth labels from
\cref{sec:dataset-labeling}; columns indicate \Acrylic's outcomes
as defined in \cref{sec:eval-protocol}.}
  \label{tab:eval-cm}
\end{table}

\subsubsection{RQ2: Repair Effectiveness}
\label{sec:rq2-repair}

RQ2 asks how often a manual repair eliminates \Acrylic's report on leaky benchmarks, and how
often a report persists even after the underlying leak is fixed.

We attempted repairs on the \EvalBenchLeak{} leaky benchmarks.
After repair, \EvalLeakFixLeakReportFree{} became
report-free; these are the fixed true negatives (FTNs). The remaining
\EvalLeakFixStillLeakReport{} still produced a report; these are the fixed false
positives (FFPs). This yields an FTN rate of
\EvalRepairLeakReportFreeGivenAttempt{} and an FFP rate of
\EvalRepairFFPRate{}.

Of the \EvalLeakFixAttempted{} repairs, \EvalLeakFixKindLeakFix{} were direct leak
fixes that discharge the missing obligation without restructuring the disposal logic;
\EvalLeakFixKindLeakFixVerified{} of them became report-free.
The other \EvalLeakFixKindBoth{} also required a semantics-preserving refactoring that makes
the disposal loop explicit in a form \Acrylic can verify, and all became report-free.
For example, we rewrote \<while ((s = q.poll()) != null) \{ ... \}> as
\<while (!q.isEmpty()) \{ s = q.poll(); ... \}>,
a form \Acrylic recognizes (\cref{sec:java-dispose-loop}).

When feasible, we submitted fixes corresponding to these benchmark repairs upstream. We filed
\EvalPRSubmitted{} pull requests; \EvalPRMerged{} have been accepted as of submission
time, and \EvalPROpen{} remain pending review. For the remaining repaired
benchmarks, we did not submit a pull request because the repository was inactive
or otherwise unsuitable for upstreaming.
\Cref{lst:pr-accepted} shows a representative repair whose pull request was accepted.
In the original code, the loop iterated over the underlying streams and called
\<close()> on each one in sequence. But if a \<close()> call threw an exception, the method exited
immediately, leaving the remaining streams unclosed. The repair catches and records each exception, and rethrows after the loop if any occurred.

\begin{figure}[b]
\centering
\begin{lstlisting}[basicstyle=\scriptsize\ttfamily,columns=fullflexible,keepspaces=true]
@Override
public void close() throws IOException {
(*@\diffadd{+ IOException failure = null;}@*)
  for (InputStream stream : mInputStreams) {
(*@\diffdel{-\phantom{xx}  stream.close();}@*)
(*@\diffadd{+\phantom{xx}   try \{}@*)
(*@\diffadd{+\phantom{xxxx}       stream.close();}@*)
(*@\diffadd{+\phantom{xx}   \} catch (IOException e) \{}@*)
(*@\diffadd{+\phantom{xxxx}         if (failure == null) failure = e;}@*)
(*@\diffadd{+\phantom{xxxx}         else failure.addSuppressed(e);}@*)
(*@\diffadd{+\phantom{xx}   \}}@*)
  }
(*@\diffadd{+ if (failure != null) throw failure;}@*)
}
\end{lstlisting}
\vspace{-1ex}
\caption{Accepted upstream repair for exception-safe disposal of an owning resource collection.}
\label{lst:pr-accepted}
\end{figure}

\subsubsection{RQ3: Error Analysis and Verification Blockers}
\label{sec:rq3-limitations}

RQ3 asks what limitations explain
(i) reports on originally leak-free benchmarks and
(ii) reports that remain even after the underlying leak is fixed.
\Cref{tab:eval-limitations} summarizes these limitations;
the same limitations explain both kinds of reports.

\begin{table}[t]
  \centering
  \small
  \begin{tabular}{@{\extracolsep{\fill}}lrr@{}}
    \toprule
    \textbf{Limitation family} & \textbf{FP} & \textbf{FFP} \\
    \midrule
    Unsupported obligation transfer / collection-operation modeling
      & \EvalFPTransferGaps{} & \EvalFFPTransferGaps{} \\
    Conditional reasoning beyond current dataflow
      & \EvalFPLifecycleGaps{} & \EvalFFPLifecycleGaps{} \\
    Uncertified disposal loops
      & \EvalFPDisposalCertGaps{} & \EvalFFPDisposalCertGaps{} \\
    Boundary / out-of-model cases
      & \EvalFPBoundaryOtherGaps{} & \EvalFFPBoundaryOtherGaps{} \\
    \midrule
    \textbf{Total}
      & \textbf{\EvalFP{}}
      & \textbf{\EvalLeakFixStillLeakReport{}} \\
    \bottomrule
  \end{tabular}
  \caption{The most common limitations causing false positives on leak-free benchmarks
  (FP) and repaired benchmarks that remain reported (FFP).}
  \label{tab:eval-limitations}
\end{table}

The largest limitation family is \emph{unsupported obligation transfer / collection-operation modeling}.
These cases arise when the code uses Java collection operations whose effect on
ownership or obligation \Acrylic does not yet
model precisely enough.
Representative cases include discarding removals such as \<remove(Object)> and
\<clear()>, which our approach permits only when the collection is already in
state $\widehat O$; and iterator-based removal patterns
using \<Iterator.remove()>, which currently fall outside \Acrylic's model.
In these cases, the code is leak-free,
but \Acrylic does
not verify the corresponding source-level collection-operation pattern.

The second family is \emph{conditional reasoning beyond current dataflow}. These
cases require path-sensitive reasoning not captured by the current flow-sensitive analysis.
They arise most often in guarded owning-field
disposal, where a \CollectionFieldDestructor method discharges an owning field's obligation only along paths satisfying a boolean guard.
More rarely, they arise in conditional initialization, where a collection obligation is
introduced only on some paths. Verifying such cases would require correlating
control-flow predicates with obligation creation and disposal.

The remaining two limitation families occur only among originally leak-free
benchmarks. \emph{Uncertified disposal loops} are cases where the code is
intended to discharge the collection obligation, but the current implementation
does not recognize the cleanup structure as a certified disposal loop.
Representative cases include callback-mediated disposal through helper methods and
traversals over copies of collection fields, which \Acrylic does not recognize
as discharging the original field's obligation.
\emph{Boundary / out-of-model cases} are programs whose correctness depends on
behaviors not captured by \Acrylic's verification model.

\Cref{lst:fp-remove,lst:fp-guarded,lst:fp-unsupported-loop,lst:fp-exit}
show representative false positives from the limitations in \cref{tab:eval-limitations}.

\Cref{lst:fp-remove} illustrates individual removal and disposal.
Method \<remove(...)> removes the stream \<input> from the owning collection
\<inputs> and immediately calls \<close()> on it.
\Acrylic reports the call to \<inputs.remove(input)> because it requires the
collection's obligation to be discharged before removal.
It cannot account for the separate disposal of the removed stream while
other elements still have outstanding obligations.

\begin{figure}[t]
\captionsetup{justification=raggedright,singlelinecheck=false}
\begin{minipage}[t]{0.48\textwidth}
\centering
\begin{lstlisting}[basicstyle=\scriptsize\ttfamily,escapechar=|]
public void remove(@Owning InputStream input)
    throws IOException {
  inputs.remove(input);
  input.close();
}
\end{lstlisting}
\vspace{-1ex}
\caption{Individual removal and disposal in \<QueryResources.remove()>, simplified from \url{github.com/BaseXdb/basex}.}
\label{lst:fp-remove}
\end{minipage}\hfill
\begin{minipage}[t]{0.48\textwidth}
\centering
\begin{lstlisting}[basicstyle=\scriptsize\ttfamily,escapechar=|]
@CollectionFieldDestructor("readers")
public void close() throws IOException {
  if (closed) {
    return;
  }
  for (Reader r : readers) {
    try {
      r.close();
    } catch (IOException e) {
    }
  }
  closed = true;
}
\end{lstlisting}
\vspace{-1ex}
\caption{Guarded destructor in \<ChunkConcatReader.close()>, simplified from \url{github.com/Atmosphere/atmosphere}.}
\label{lst:fp-guarded}
\end{minipage}
\end{figure}

\Cref{lst:fp-guarded} shows a case beyond \Acrylic's current dataflow reasoning. This \CollectionFieldDestructor method is leak-free, but \Acrylic does not
verify that the obligation on owning collection field \<readers> is discharged on
all method exits, because disposal is guarded by boolean state.

\Cref{lst:fp-unsupported-loop} shows a callback-mediated disposal loop in a \CollectionFieldDestructor method.
Method \<close()> passes a closing action to \<withAll()>, which iterates
over the owning collection \<targets> and invokes the action to dispose each stream.
The helper catches individual closing failures so that cleanup continues
for the remaining streams.
This code is leak-free, but \Acrylic does not yet verify this higher-order cleanup idiom.

\begin{figure}[t]
\captionsetup{justification=raggedright,singlelinecheck=false}
\begin{minipage}[t]{0.48\textwidth}
\centering
\begin{lstlisting}[basicstyle=\scriptsize\ttfamily,escapechar=|]
@CollectionFieldDestructor("targets")
public void close() throws IOException {
  withAll(stream -> stream.close());
}

private void withAll(IOAction action)
    throws IOException {
  IOException failure = null;
  for (OutputStream target : targets) {
    try { action.withStream(target); }
    catch (IOException e) { failure = e; }
  }
  if (failure != null) throw failure;
}
\end{lstlisting}
\vspace{-1ex}
\caption{Uncertified disposal loop in \<TeeOutputStream.close()>, simplified from \url{github.com/gradle/gradle-profiler}.}
\label{lst:fp-unsupported-loop}
\end{minipage}\hfill
\begin{minipage}[t]{0.48\textwidth}
\centering
\begin{lstlisting}[basicstyle=\scriptsize\ttfamily,escapechar=|]
for (int i = 0; i < _socks.size(); i++) {
  Socket nodeSock = _socks.get(i);
  DriverToMapperMessage msg =
      new DriverToMapperMessage();
  try {
    msg.write(nodeSock);
    nodeSock.close();
  } catch (Exception e) {
    System.exit(1);
  }
}
\end{lstlisting}
\vspace{-1ex}
\caption{Early termination via \<System.exit()> in \<CallbackManager.registerNode()>, simplified from \url{github.com/h2oai/h2o}.}
\label{lst:fp-exit}
\end{minipage}
\end{figure}

\Cref{lst:fp-exit} shows a method that iterates over \<\_socks>, an owning collection of
sockets. A failure in \<msg.write(nodeSock)> causes it
to call \<System.exit(1)> before the remaining sockets are
disposed. This execution is leak-free in practice, since the OS reclaims the
underlying resources when the process terminates. \Acrylic, however,
checks that the collection obligation has been discharged at method exits, and
thus reports the case.

Taken together, these examples indicate that the remaining reports stem from a
small set of limitations that are not fundamental to our approach and can be addressed in future work.

\subsubsection{Annotation Burden}
\label{sec:annotation-burden}
Across the \EvalBenchScored{} benchmarks, the annotated
programs contain \EvalAnnTotal{} user-written annotations in total, with
median \EvalAnnMedian{} annotations per benchmark, mean \EvalAnnMean{}, maximum
\EvalAnnMax{}, and \EvalAnnZero{} benchmarks requiring no annotations at all. Because these benchmarks are reduced programs, these numbers do not indicate annotation density in full programs.  Since annotations need only be written on code involving resource collections, we expect the density to be low.

\subsection{Selection Bias from Excluded Cases}
\label{sec:eval-attrition}

To investigate potential selection bias from the reduction and compilation
failures described in \cref{sec:dataset-mining}, we sampled cases from
both groups and ran \Acrylic on them. After excluding test directories, 244 reduction failures and 212
compilation failures remain, giving a population of 456 cases.
We sampled 40 cases total, based on a finite-population calculation (95\%
confidence, 15-percentage-point margin). We split the sample in proportion to the sizes of the two groups: 21 reduction failures and 19 compilation failures.
To construct the sample, we examined cases in random order, applying the discard criterion from
\cref{sec:dataset-sampling} until each sample was filled. We constructed
compilable programs through manual reduction or edits to Specimin output,
keeping the declarations we had asked Specimin to preserve
(\cref{sec:dataset-mining}). We assigned ground-truth labels and
computed confusion-matrix outcomes using the definitions in
\cref{sec:dataset-labeling,sec:eval-protocol}.

\Cref{tab:eval-attrition} compares the samples with the original benchmark set.
\Acrylic reported all 17 leaky programs in the samples. Precision was similar to that on the benchmarks (63\% versus \EvalPrecision{}), while the false-positive
rate was higher (43\% versus \EvalFPRate{}). The false-positive rate also differed
between reduction and compilation failures (60\% versus 31\%).
Thus, excluding these failures does not appear to inflate recall or precision, but it may understate the false-positive rate.

\begin{table}[t]
\captionsetup{justification=raggedright,singlelinecheck=false}
\small
\setlength{\tabcolsep}{1.5pt}
\begin{minipage}[t]{0.495\textwidth}
\vspace{0pt}
\centering
  \begin{tabular}{@{}lrrrrrrr@{}}
    \toprule
     & \textbf{N} & \textbf{TP} & \textbf{FP} & \textbf{FN} & \textbf{TN}
     & \multicolumn{1}{c}{\begin{tabular}[b]{@{}c@{}}\textbf{Preci-}\\\textbf{sion}\end{tabular}} & \textbf{FPR} \\
    \midrule
    Benchmarks           & \EvalBenchTotal{} & \EvalTP{} & \EvalFP{} & \EvalFN{} & \EvalTN{} & \EvalPrecision{} & \EvalFPRate{} \\
    \midrule
    Reduction failures   &  21 & 11 &  6 & 0 &  4 & 65\% & 60\% \\
    Compilation failures &  19 &  6 &  4 & 0 &  9 & 60\% & 31\% \\
    Both samples         &  40 & 17 & 10 & 0 & 13 & 63\% & 43\% \\
    \bottomrule
  \end{tabular}
  \caption{\Acrylic on the benchmarks and on the samples of reduction and compilation failures.}
  \label{tab:eval-attrition}
\end{minipage}\hfill
\begin{minipage}[t]{0.482\textwidth}
\vspace{0pt}
\centering
\begin{tabular}{@{}lrw{c}{12pt}w{c}{12pt}w{c}{12pt}w{c}{12pt}r@{}}
\toprule
&
& \multicolumn{2}{c}{RLC-only}
& \multicolumn{2}{c}{Acrylic-only}
& \\
\cmidrule(lr){3-4}\cmidrule(lr){5-6}
Project & \multicolumn{1}{c}{\smash{\begin{tabular}[b]{@{}c@{}}Collec-\\tions\end{tabular}}} & TP & FP & TP & FP & \multicolumn{1}{c@{}}{\smash{\begin{tabular}[b]{@{}c@{}}Annota-\\tions\end{tabular}}} \\
\midrule
ZooKeeper  & 3 & 0 & 8 & 1 & 4 & 3 \\
Hadoop     & 4 & 1 & 8 & 2 & 3 & 6 \\
HBase      & 2 & 0 & 2 & 1 & 3 & 2 \\
plume-util & 0 & 0 & 0 & 0 & 0 & 0 \\
\midrule
\textbf{Total} & \textbf{9} & \textbf{1} & \textbf{18}
  & \textbf{4} & \textbf{10} & \textbf{11} \\
\bottomrule
\end{tabular}
\caption{Comparison of RLC and \Acrylic on four Java projects.
TP and FP columns count reports produced by only one checker.
Collection counts are the distinct resource collections represented
in these reports; annotations are those added for \Acrylic.}
\label{tab:rlc-acrylic-comparison}
\end{minipage}
\end{table}

\subsection{Comparison with the Resource Leak Checker}
\label{sec:rlc-comparison}

RQ4 asks how the reports of \Acrylic and RLC differ on full Java projects.
We analyzed the same four projects and modules
as the original RLC evaluation~\cite{Shadab25}:
ZooKeeper (\texttt{zookeeper-server}), Hadoop (\texttt{hadoop-hdfs}), HBase
(\texttt{hbase-server}, \texttt{hbase-client}), and plume-util.

\paragraph{Methodology.}
We began with the annotated project sources used in the original RLC
evaluation and migrated annotations whose names or qualifier definitions
had changed in the more recent RLC version on which \Acrylic is based.
Both RLC and \Acrylic used the migrated annotations; for \Acrylic, we also
added annotations related to resource collections.
Following the original RLC evaluation~\cite{Shadab25}, we considered only reports involving JDK-defined resource types.
We identified reports by source file, category, and message, ignoring source
offsets that shifted when annotations were added.
Reports with the same identifying information were counted once per checker.
We examined the reports unique to each checker and classified each as a true or false positive.

\paragraph{Results.}
\Cref{tab:rlc-acrylic-comparison} summarizes the 33 reports retained for comparison,
associated with 9 resource collections across the four projects.

RLC produced 18 false-positive reports absent from \Acrylic's output.
These arose at collection boundaries because RLC does not model collection ownership:
11 rejected a resource type used as a type argument of a resource collection,
and 7 reported a leak when a resource was stored in a collection or borrowed while iterating over one.
RLC also produced one true-positive report about an individual resource that had been stored in a collection;
\Acrylic reported the same leak.

\Acrylic produced 14 reports absent from RLC's output: 4 true positives
identifying four distinct defects, and 10 false positives.
All four true positives involved exceptional control flow. Three reports
identified disposal loops in which an exception while disposing one
resource could prevent later resources from being disposed. The fourth
identified partial construction of a resource array, where an exception while
acquiring a later element leaves an earlier element undisposed.
We filed \RlcCmpPRSubmitted{} pull requests to repair these defects; \RlcCmpPRMerged{} have
been merged as of submission time, and \RlcCmpPROpen{} remains open.
The 10 false positives fall into three categories. Five arose from
limitations in ownership transfer or collection updates, including iterator
removal and indexed array assignments.
Three arose from limitations in lifecycle modeling or conditional disposal.
The remaining two involved disposal loops that \Acrylic does not certify.

\paragraph{Annotation burden.}
Across the four projects, we added a modest 11 annotations in 7 source files
for \Acrylic. Nine were \Acrylic-specific: 4
\CollectionFieldDestructor annotations, 3 \OwningCollection
annotations, 1 \NotOwningCollection annotation, and 1
\CreatesMustCallFor\<("this")> annotation.
The remaining two were RLC \NotOwning annotations.
All of these were added on top of the annotations inherited from the original RLC evaluation.

\section{Limitations and Threats to Validity}
\label{sec:limitations-validity}

\subsection{Limitations}
\label{sec:limitations}

\Acrylic does not track the exact
set of elements in a resource collection.
Consequently, outside a certified disposal loop, it cannot
infer that repeated removal and disposal of individual elements has emptied the
collection and discharged its collective obligation.

\Acrylic permits at most one owning reference for a resource collection at a time.
Programs that rely on obligation-changing mutation through multiple aliases,
or use responsibility-transfer patterns outside those modeled by \Acrylic, may
therefore require refactoring to pass the checker.

The current implementation targets resource collections whose declared element
or component types have non-empty \MustCall specifications and models
only selected JDK collection APIs. It does not model concurrent mutation or
cross-thread ownership transfer.

\Acrylic's checks, including disposal-loop certification, are relative to the exception model of
\cref{sec:exception-handling}.

Our soundness argument covers the core model, not \Acrylic's implementation.  Beyond the exception model, \Acrylic relies on the soundness of RLC's Must-Call and Called-Methods analyses. We
have not evaluated how readily the approach transfers to other typestate or
resource-analysis frameworks.

\subsection{Threats to Validity}
\label{sec:threats}
\paragraph{Internal Validity.}
Ground-truth labeling involves human judgment about whether a resource is disposed within
its intended lifecycle. Each benchmark was labeled independently by two authors, and
disagreements were resolved through discussion, but ambiguous cases remain possible.
Reduction may omit contextual behavior from the original projects, and
reduction and compilation screening may bias the dataset toward simpler,
more self-contained patterns.
On 40 sampled excluded cases (\cref{sec:eval-attrition}), \Acrylic had similar precision and recall but a higher false-positive rate, indicating that the benchmarks may underestimate the false-positive rate.

\paragraph{Construct Validity.}
The repair evaluation requires judgment
about what constitutes a developer-acceptable patch and, in some cases, a
semantics-preserving refactoring to make the intended disposal
structure explicit.

\paragraph{External Validity.}
The dataset was constructed from 500 GitHub Java projects to obtain
resource-collection examples, but this does not yield an estimate of their prevalence in Java
programs. Its filtering, reduction, and
sampling may under-represent framework-driven or otherwise complex lifecycle
patterns.
Accordingly, the reported precision and recall characterize the evaluated
dataset and may not hold for arbitrary Java
resource-collection code. Annotation counts on the minimized benchmarks should
not be interpreted as estimates of whole-program annotation effort. The four-project comparison
with RLC provides complementary evidence on unreduced code, but may not generalize beyond the analyzed projects and modules.

\section{Related Work}
\label{sec:related}

\newcommand{\myparagraph}[1]{\emph{#1}}

\myparagraph{Must-call types.}
Our work extends the Resource Leak Checker~\cite{KelloggSSE2021}, a
sound, modular checker for resource leaks in Java based on
must-call specifications and accumulation-style reasoning~\cite{KelloggECOOP22}.
That work verifies leak freedom for \emph{individual} resources; we extend RLC to
collections of resources. Our work is complementary to inference of
resource-management specifications~\cite{Shadab23}; inference for \Acrylic's annotations remains as future work.

\myparagraph{Leak detection, bug finding, and automated repair.}
Prior static leak detectors include interprocedural analyses such as Tracker~\cite{TorlakChandraICSE10}
and finite-state property checkers such as Grapple~\cite{ZuoEuroSys19},
built on graph-processing systems like Graspan~\cite{WangASPLOS17}.
These approaches do not specifically address
modular verification of bulk disposal of resource collections in Java.
A separate line of work targets \emph{automated repair of leaks} rather than verification:
RLFixer~\cite{UttureFSE23} generates repairs for leak warnings from detectors such as RLC, Infer, and SpotBugs.
Arodnap~\cite{MalakarASE25} repairs leaks in \emph{resource wrappers}, targeting
wrapper-mediated lifecycles rather than collections.
Our work is complementary: it addresses verification of resource collections,
and its reports could also serve as input to repair pipelines.\looseness=-1

\myparagraph{Industrial analyzers and resource-leak rules.}
Several widely used static-analysis tools report resource leaks.
For example, the industrial analyzer Infer reports resource leaks in Java~\cite{InferTool}.
Other tools provide leak-related rules or inspections,
including SpotBugs's obligation checks~\cite{SpotBugsBugDescriptions},
PMD's \<CloseResource> rule~\cite{PMDCloseResource},
SonarSource's \<S2095> rule ``Resources should be closed''~\cite{SonarS2095},
and IDE analyses such as Eclipse's resource-leak analysis~\cite{EclipseAvoidLeaks} and
JetBrains' ``opened but not safely closed'' inspections~\cite{JetBrainsIOResource}.
These tools are useful in practice, but they do not specifically reason about
disposal of resources stored in collections.

\myparagraph{Typestate analysis beyond single objects.}
Typestate analysis was first described by Strom and Yemini~\cite{Strom86}. Subsequent work explored more expressive and
practical typestate checking, including systems that address aliasing.
For example, Fugue~\cite{DeLineFahndrichFugue04} and Vault~\cite{DeLine2001Vault} apply
protocol checking to resource-management protocols, and
PLURAL~\cite{Plural08} addresses protocol compliance in the presence of aliasing via access permissions.
Bierhoff and Aldrich's modular typestate checking of aliased objects further develops this permission-based
approach~\cite{BierhoffAldrichOOPSLA07}.
Other work studies typestate verification under aliasing~\cite{FinkYahavISSTA06} and
analyses of multiple interacting objects~\cite{NaeemLhotakOOPSLA08}.
Contracts~\cite{HelmHG1990} specify the obligations of objects that cooperate in a
behavioral composition; must-call obligations are a narrower kind of obligation that a checker can verify.
Unlike these general protocol systems, our analysis extends must-call reasoning to collections
whose resource obligations change as elements are added and removed.

\myparagraph{Ownership, uniqueness, and permission-based alias control.}
Our approach relates to ownership types and uniqueness for controlling aliasing in object-oriented
programs~\cite{ClarkeOOPSLA98,ClarkeDrossopoulouOOPSLA02,Boyapati2003}.
\Acrylic uses analysis-tracked ownership to restrict obligation-changing operations on
resource collections.
Rust's ownership and borrowing discipline controls aliasing and mutable access at
the language level~\cite{Rust}; \Acrylic instead enforces an ownership restriction
through static analysis.  \Acrylic does not currently allow for borrowing, and we did not see a need for it in practice; but, it could be a useful future extension if the need arises.
Region-based memory management guarantees deallocation by restricting object lifetimes to
regions~\cite{TofteBEH2004,BoyapatiSBR2003,ZhaoNV2004}; \Acrylic leaves object lifetimes unrestricted and
restricts only obligation-changing mutation.

\myparagraph{Memory-leak analysis for containers.}
Memory management can also involve collections of owned objects.
Heine and Lam present a static analysis for detecting memory leaks and double deletions
of objects held in polymorphic C/C++ containers, based on unique ownership~\cite{HeineICSE06}.
Their analysis infers ownership over the whole program, whereas \Acrylic is modular.

\myparagraph{Empirical studies and datasets.}
Empirical studies have characterized resource-leak defects and recurring repair patterns
in Java projects~\cite{GhanavatiEMSE20}. DroidLeaks catalogs real resource-leak bugs in
Android apps for evaluating leak-detection techniques~\cite{DroidLeaksEMSE19}.
Our evaluation dataset instead focuses specifically on resource collections and
consists of minimized Java programs derived from resource-collection usages in
open-source projects (\cref{sec:dataset}).

\section{Conclusion}
\label{sec:conclusion}
We presented a modular static analysis for verifying leak freedom of resources
stored in mutable collections. Our approach extends RLC with collective
obligations, exact ownership of obligation-changing operations, and certified
disposal loops. We formalized these ideas in a core model with a soundness
proof sketch and implemented them for Java in \Acrylic.

On our dataset of \EvalBenchScored{} minimized Java programs derived from
open-source repositories, \Acrylic achieves \EvalPrecision{} precision and
\EvalRecall{} recall. We also compared \Acrylic with RLC on four unreduced Java
projects from RLC's prior evaluation; \Acrylic eliminated collection-related false
positives produced by RLC and identified additional resource-leak defects.
Across both evaluations, we filed \EvalAllPRSubmitted{} upstream pull requests,
of which \EvalAllPRMerged{} have been merged.

Future work includes modeling additional ownership-transfer and collection-operation
patterns, such as individual removal and disposal, and iterator-based removal.
We also plan to extend disposal-loop certification to indirect traversal patterns,
such as callback-based traversal and traversal over copies of owning fields.
Finally, specification effort could be reduced by extending existing
resource-management specification inference~\cite{Shadab23} to infer
collection ownership and transfer specifications.

\section*{Data-Availability Statement}
\label{sec:data-availability}
The artifact for this paper consists of \Acrylic's implementation, a benchmark of
100 minimized Java programs with ground-truth labels, the 40 programs sampled from
reduction and compilation failures (\cref{sec:eval-attrition}), our annotations and
report labels for the comparison with RLC (\cref{sec:rlc-comparison}), and the
scripts needed to reproduce the evaluation. These materials are included in anonymized form as
supplementary material for this submission. We will also provide a
curated and documented packaging of the same artifact for the artifact-evaluation
process.

\bibliographystyle{ACM-Reference-Format}
\bibliography{local,plume-bib/bibstring-abbrev,plume-bib/types,plume-bib/dispatch,plume-bib/ernst,plume-bib/soft-eng,plume-bib/crossrefs}

\appendix
\section{Soundness Proof Sketch}
\label{app:proof-sketch}
\raggedbottom

This appendix expands the soundness argument in \cref{sec:soundness} for the
core language of \cref{sec:model}. We first state the property to prove.  We then
define the run-time and abstract states and give the language and its rules.
To keep the appendix self-contained, we restate the core language and the static
rules of \cref{sec:intra-ownership-inference,sec:inter,sec:fields}, including the
rules that the main text omits.
Finally, we relate the two states and prove the soundness theorem.

\subsection{Soundness Goal}

A \emph{must-call obligation} means that \<close> still has to be called
on a resource. Allocating a resource creates an obligation for that resource.
Calling \<close> on the resource discharges its obligation.

Resource obligations may also be held by a resource collection
stored in an owning field. The enclosing object is then
responsible for these obligations, and its \<close> method must discharge them.

Execution starts with no objects and no obligations.  A leak occurs if
\<main> returns while an obligation is still outstanding.  We prove that
this cannot happen in a program that passes the static checks, i.e., that
such a program is leak-free (\cref{sec:model}).

\subsection{Run-time and Abstract States}

There are three kinds of run-time objects: resources, resource
collections, and class objects. We use \emph{collection} as shorthand for \emph{resource
collection} throughout this proof.
Let $\mathsf{ResObj}$, $\mathsf{CollObj}$, and $\mathsf{ClassObj}$ be
pairwise-disjoint sets of run-time object identities for resources,
collections, and class objects.
We write $\rho$, $\kappa$, and $o$ for elements of these sets, respectively.
Variables $r$, $\cvar$, and $x$ refer to resources,
collections, and class objects, respectively. In a method body,
$\mathsf{this}$ refers to the receiver.

A run-time state is
\[
  \sigma=(V,H,K,R).
\]
Let $\mathsf{Var}$ be the set of run-time variable names.  The local map has
type
\[
  V:\mathsf{Var}\rightharpoonup
    (\mathsf{ResObj}\uplus\mathsf{CollObj}\uplus\mathsf{ClassObj}).
\]
It gives the value of each assigned variable. Every class has one owning
collection field, named $\mathsf{f}$. The heap $H$ is a partial map from class objects
to pairs $(C,\kappa)$, where $C$ is a class name and $\kappa$ is the
collection stored in $\mathsf{f}$. We write
\[
  H(o)=(C,\kappa),
  \qquad
  \mathsf{class}_{H}(o)=C,
  \qquad
  H(o,\mathsf{f})=\kappa.
\]

The collection store
\[
  K:\mathsf{CollObj}\rightharpoonup\mathcal P(\mathsf{ResObj})
\]
maps each allocated collection to its elements.  Collections contain only
resources.

The set
\[
  R\subseteq\mathsf{ResObj}
\]
contains the resources with an outstanding must-call obligation.

The static analysis uses a state
\[
  S=(\Lambda,\Gamma).
\]
Must-call obligations belong to resources. The static state records where
responsibility for discharging those obligations lies.
The set $\Lambda$ contains resource and object variables that carry
responsibility. If $r\in\Lambda$, then $r$ is responsible for discharging the
obligation of the resource it denotes. If $x\in\Lambda$, then $x$ is
responsible for discharging the resource obligations in the collection field
of the object it denotes.

A \emph{collection location} is either a collection variable or the collection
field of the current receiver:
\[
  \ell\in\mathsf{CLoc}::=\cvar\mid\mathsf{this}.\mathsf{f}.
\]
The ownership environment
\[
  \Gamma:\mathsf{CLoc}\to\mathsf{CState}
\]
maps each collection location to its current state.
The collection ownership states form the lattice
\[
  q\in\mathsf{CState}::=\bot\mid N\mid\widehat O\mid O\mid\top.
\]
States $\widehat O$ and $O$ are owning states.  State $\widehat O$ means that
the collection has no outstanding collective obligation: none of its resources
has an outstanding must-call obligation.
State $O$ means that the collection may have an outstanding collective
obligation, i.e., may contain resources with outstanding obligations.
State $N$ means that the location is a non-owning reference. It may refer to a collection
containing resources with outstanding obligations, but this location is not responsible for
disposing them.

The analysis also uses $\bot$ and $\top$. Let $\bot_{\Gamma}$ map every
collection location to $\bot$:
\[
  \bot_{\Gamma}(\ell)=\bot\quad\text{for every }\ell\in\mathsf{CLoc}.
\]
State $\top$ arises when control-flow paths disagree about
ownership. It cannot be used for an operation that requires ownership.

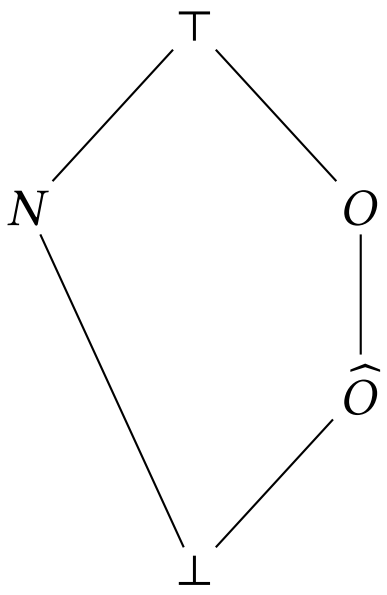
\begin{figure}[H]
  \centering
  \begin{tikzpicture}[
    every node/.style={inner sep=1.5pt},
    level/.style={sibling distance=18mm, level distance=8mm}
  ]
    \node (top) at (0,2.4) {$\top$};
    \node (n) at (-1.1,1.2) {$N$};
    \node (o) at (1.1,1.2) {$O$};
    \node (ohat) at (1.1,0) {$\widehat O$};
    \node (bot) at (0,-1.2) {$\bot$};
    \draw (bot) -- (n) -- (top) -- (o) -- (ohat) -- (bot);
  \end{tikzpicture}
  \caption{Collection ownership state lattice.  In particular,
  $\widehat O\sqcup O=O$, $N\sqcup O=\top$, and
  $N\sqcup\widehat O=\top$.}
  \label{fig:proof-lattice}
\end{figure}

Together, $\Lambda$ and $\Gamma$ account for the outstanding obligations in
$R$: responsibility may be carried by a resource or object variable in
$\Lambda$, or by a collection location tracked by $\Gamma$. This relationship
is made precise by the abstraction relation in \cref{sec:proof-abstraction}.

For collection states, $q_1\sqcup q_2$ is the least upper bound of $q_1$ and
$q_2$ in this lattice. Ownership environments join pointwise:
\[
  (\Gamma_1\sqcup\Gamma_2)(\ell)
  =
  \Gamma_1(\ell)\sqcup\Gamma_2(\ell).
\]

The $\Lambda$ components join by set union:
\[
  \Lambda_1\sqcup\Lambda_2
  =
  \Lambda_1\cup\Lambda_2.
\]

Therefore, complete static states join as follows:
\[
  (\Lambda_1,\Gamma_1)\sqcup(\Lambda_2,\Gamma_2)
  =
  (\Lambda_1\cup\Lambda_2,\Gamma_1\sqcup\Gamma_2).
\]

\subsection{Core Language}
\label{sec:proof-core-language}

The core language is given in \cref{fig:proof-language}. The nonterminals $P$,
$D$, $d$, $b$, $s$, and $\tau$ denote programs, class declarations, method
declarations, method bodies, statements, and method returns, respectively.
Let $C$ range over class names, $m$ and $n$ over method names, $p$ over
collection parameters, $r$, $\cvar$, and $x$ over resource, collection, and
class-object variables, respectively, $\ell$ over collection locations, $u$
over receivers, $q_p$ and $q_r$ over qualifier values, and $a$ over optional
method annotations.
For simplicity, we use separate kinds of variables for resources, collections,
and class objects, rather than enforcing their distinctness with a type system.

\begin{figure}[H]
  \centering
  \small
  \[
  \begin{array}{rcl}
  P &::=& D^*;\ \mathsf{main}\ \{b_{\mathsf{main}}\}\\[1mm]
  D &::=& \mathsf{class}\ C\;
       \{\ \mathsf{field}\ \mathsf{f}:=\mathsf{newColl}();\ d^*;\
         \mathsf{close}()\ \{b_{\mathsf{close}}\}\}\\
  d &::=& a\ m(\mathsf{@}q_p\ p)\mathbin{\to}\mathsf{@}q_r\ \{b_m\}\\
  b &::=& s;\tau\\
  s &::=& \mathsf{skip}
      \mid r:=\mathsf{newResource}()
      \mid r.\mathsf{close}()
      \mid r_1:=r_2\\
    &\mid& \cvar:=\mathsf{newColl}()
      \mid \cvar_1:=\cvar_2
      \mid \ell.\mathsf{add}(r)\\
    &\mid& r:=\ell.\mathsf{rremove}()
      \mid \ell.\mathsf{dremove}(r)
      \mid \ell.\mathsf{clear}()
      \mid \disposeLoop(\ell)\\
    &\mid& x:=\mathsf{new}\ C()
      \mid x_1:=x_2
      \mid \cvar:=\mathsf{this}.\mathsf{f}
      \mid \mathsf{this}.\mathsf{f}:=\cvar\\
    &\mid& \mathsf{call}\ u.\mathsf{close}()
      \mid \cvar_y:=\mathsf{call}\ u.m(\cvar_x)
      \mid s;s
      \mid \mathsf{if}\ (*)\ \mathsf{then}\ s\ \mathsf{else}\ s\\
  \tau &::=& \return\mid\mathsf{return}\ \cvar\\
  \ell &::=& \cvar\mid\mathsf{this}.\mathsf{f}\\
  u &::=& x\mid\mathsf{this}\\
  q_p,q_r &::=& N\mid O\\
  a &::=& \epsilon
       \mid \Creates
  \end{array}
  \]
  \caption{Core language.}
  \label{fig:proof-language}
\end{figure}

A program consists of class declarations and a distinguished
\<main> body, where execution begins. Methods belong to classes and
execute with a receiver, written \<this>; the \<main> body has no
receiver.

Each class has one private owning collection field, named $\mathsf{f}$, which
can be accessed only as $\mathsf{this}.\mathsf{f}$. The field is initialized
with a fresh empty collection. Every class has a distinguished no-argument method
called \<close>
that must discharge the resource obligations in the field.
Extending the language to multiple fields or to other destructor methods
is straightforward, so we omit it for simplicity.

Every method other than \<close> has exactly one parameter $p$, which must be a
collection, and returns a collection. A call to such a method supplies an
argument and stores its result.
Statements $s$ include resource and collection operations, field operations,
method calls, sequencing, and conditionals; the condition $(*)$
nondeterministically selects either branch. Statements do not contain returns.
A complete body $b$ is a statement $s$
followed by a terminal return $\tau$. Thus, every method body and the body of \<main>
contain exactly one return, at the end. More specifically, every method other than \<close> ends with
$\mathsf{return}\ \cvar$, whereas \<close> and \<main> end with a return
that has no value.

In a call $\cvar_y:=\mathsf{call}\ u.m(\cvar_x)$, the variables $\cvar_x$ and
$\cvar_y$ are distinct. Allowing them to be the same variable
would combine the call with an overwrite of its argument, so we keep the two
operations separate in the core language. The same update can be expressed
by storing the call result in a fresh variable and then using the collection
assignment $\cvar_1:=\cvar_2$.

A method's parameter $p$ has qualifier $\mathsf{@}q_p$, and its return has
qualifier $\mathsf{@}q_r$, where $q_p,q_r\in\{N,O\}$ are the corresponding states.
State $\widehat O$ is inferred
within method bodies and does not appear in method declarations.

The operation $\ell.\mathsf{add}(r)$ inserts a resource into a collection.
A returning removal $r:=\ell.\mathsf{rremove}()$ removes one element and
stores it in $r$. A discarding removal $\ell.\mathsf{dremove}(r)$ removes
the resource denoted by $r$, if it is present in the collection, without returning it, and
$\ell.\mathsf{clear}()$ removes every element. Finally,
$\disposeLoop(\ell)$ abstracts a certified disposal loop that calls \<close> on
every resource in the collection. The run-time semantics treats the disposal loop as a single operation.

The language omits constructors, inheritance, exceptions, dynamic dispatch, and
must-call methods other than \<close>. Variables are definitely assigned.

The method environment $\mathcal M$ records each method declaration:
\[
  \mathcal M(C,m)=(a,q_p\ p,q_r,b_m),
  \qquad
  \mathcal M(C,\mathsf{close})=b_{\mathsf{close}}.
\]
For a method other than \<close>, the annotation $a$, parameter
qualifier value and name $q_p\ p$, and return qualifier value $q_r$ form the method summary.
The annotation $a$
records whether a call may create a new obligation on its receiver, making the
caller responsible for the resource obligations in the receiver's field;
$q_p\ p$ and $q_r$ describe the parameter and result, respectively. The final
entry $b_m$ is the method body. The entry for \<close> records only its body.
Each class-object variable $x$
has a fixed class, written $\mathsf{class}(x)$.
An assignment $x_1:=x_2$ is permitted only when
$\mathsf{class}(x_1)=\mathsf{class}(x_2)$.
Inside a method declared in class $C$, $\mathsf{class}(\mathsf{this})=C$.
At run time, these class names agree with the objects in $V$: if $V(x)=o$,
then $\mathsf{class}(x)=\mathsf{class}_H(o)$. In a method body $C.m$,
$\mathsf{class}_H(V(\mathsf{this}))=C$.

Class names are unique. The method environment is well formed if method names
are unique within each class. The grammar ensures that every class has one unannotated
\<close> method with no parameter and no result.
A method is \emph{annotated} when $a$ is
\Creates.  An unannotated method other than
\<close> is \emph{ordinary}, and a call to it is an \emph{ordinary call}.  The body of \<main> is the program
entry and is not part of $\mathcal M$.  Every method in $\mathcal M$ therefore
has a receiver.

\subsection{Dynamic Semantics}

The function $\mathsf{loc}_{V,H}$ finds the collection denoted by a collection
location:
\[
  \mathsf{loc}_{V,H}(\cvar)=V(\cvar),
  \qquad
  \mathsf{loc}_{V,H}(\mathsf{this}.\mathsf{f})
  =H(V(\mathsf{this}),\mathsf{f}).
\]
Let $e$ range over statements and terminal returns:
\[
  e ::= s \mid \tau.
\]
We write $\sigma\xrightarrow{e}\sigma'$ when executing $e$ takes the run-time
state from $\sigma$ to $\sigma'$.
If $e$ is an $\mathsf{if}\ (*)$ statement,
execution may follow either branch.
The structural rules are given by \cref{fig:proof-dynamic-structural-rules}.

\begin{figure}[H]
  \centering
  \footnotesize
  \begin{mathpar}
  \inferrule*[right=D-skip]{
  }{
    \sigma\xrightarrow{\mathsf{skip}}\sigma
  }

  \inferrule*[right=D-seq]{
    \sigma\xrightarrow{s_1}\sigma_1 \\
    \sigma_1\xrightarrow{s_2}\sigma_2
  }{
    \sigma\xrightarrow{s_1;s_2}\sigma_2
  }

  \inferrule*[right=D-if]{
    s_b\in\{s_1,s_2\} \\
    \sigma\xrightarrow{s_b}\sigma'
  }{
    \sigma\xrightarrow{
      \mathsf{if}\ (*)\ \mathsf{then}\ s_1\ \mathsf{else}\ s_2}
      \sigma'
  }
  \end{mathpar}
  \caption{Structural run-time rules.}
  \label{fig:proof-dynamic-structural-rules}
\end{figure}

\subsubsection{Resource, Object, and Collection Rules}

\Cref{fig:proof-dynamic-object-rules,fig:proof-dynamic-collection-rules} give the run-time rules for local operations.

\begin{figure}[H]
  \centering
  \footnotesize
  \def\MathparLineskip{\lineskiplimit=0.6em\lineskip=0.6em plus 0.1em}
  \begin{mathpar}
  \inferrule*[right=D-newResource]{
    \rho\ \text{fresh}
  }{
    (V,H,K,R)\xrightarrow{r:=\mathsf{newResource}()}
    (V[r\mapsto\rho],H,K,R\cup\{\rho\})
  }

  \inferrule*[right=D-closeResource]{
    V(r)=\rho
  }{
    (V,H,K,R)\xrightarrow{r.\mathsf{close}()}
    (V,H,K,R\setminus\{\rho\})
  }

  \inferrule*[right=D-rassign]{
    V(r_2)=\rho
  }{
    (V,H,K,R)\xrightarrow{r_1:=r_2}
    (V[r_1\mapsto\rho],H,K,R)
  }

  \inferrule*[right=D-newObject]{
    o,\kappa\ \text{fresh}
  }{
    (V,H,K,R)\xrightarrow{x:=\mathsf{new}\ C()}
    (V[x\mapsto o],
     H[o\mapsto(C,\kappa)],
     K[\kappa\mapsto\emptyset],R)
  }

  \inferrule*[right=D-oassign]{
    V(x_2)=o
  }{
    (V,H,K,R)\xrightarrow{x_1:=x_2}
    (V[x_1\mapsto o],H,K,R)
  }

  \inferrule*[right=D-fieldRead]{
    H(V(\mathsf{this}),\mathsf{f})=\kappa
  }{
    (V,H,K,R)\xrightarrow{\cvar:=\mathsf{this}.\mathsf{f}}
    (V[\cvar\mapsto\kappa],H,K,R)
  }

  \inferrule*[right=D-fieldWrite]{
    V(\mathsf{this})=o \\
    H(o)=(C,\kappa_0) \\
    V(\cvar)=\kappa
  }{
    (V,H,K,R)\xrightarrow{\mathsf{this}.\mathsf{f}:=\cvar}
    (V,H[o\mapsto(C,\kappa)],K,R)
  }
  \end{mathpar}
  \caption{Run-time transitions for resources, class objects, and fields.}
  \label{fig:proof-dynamic-object-rules}
\end{figure}

\begin{figure}[H]
  \centering
  \footnotesize
  \def\MathparLineskip{\lineskiplimit=0.6em\lineskip=0.6em plus 0.1em}
  \begin{mathpar}
  \inferrule*[right=D-newColl]{
    \kappa\ \text{fresh}
  }{
    (V,H,K,R)\xrightarrow{\cvar:=\mathsf{newColl}()}
    (V[\cvar\mapsto\kappa],H,K[\kappa\mapsto\emptyset],R)
  }

  \inferrule*[right=D-cassign]{
    V(\cvar_2)=\kappa
  }{
    (V,H,K,R)\xrightarrow{\cvar_1:=\cvar_2}
    (V[\cvar_1\mapsto\kappa],H,K,R)
  }

  \inferrule*[right=D-add]{
    \mathsf{loc}_{V,H}(\ell)=\kappa \\
    V(r)=\rho
  }{
    (V,H,K,R)\xrightarrow{\ell.\mathsf{add}(r)}
    (V,H,K[\kappa\mapsto K(\kappa)\cup\{\rho\}],R)
  }

  \inferrule*[right=D-rremove]{
    \mathsf{loc}_{V,H}(\ell)=\kappa \\
    \rho\in K(\kappa)
  }{
    (V,H,K,R)\xrightarrow{r:=\ell.\mathsf{rremove}()}
    (V[r\mapsto\rho],H,
     K[\kappa\mapsto K(\kappa)\setminus\{\rho\}],R)
  }

  \inferrule*[right=D-dremove]{
    \mathsf{loc}_{V,H}(\ell)=\kappa \\
    V(r)=\rho
  }{
    (V,H,K,R)\xrightarrow{\ell.\mathsf{dremove}(r)}
    (V,H,K[\kappa\mapsto K(\kappa)\setminus\{\rho\}],R)
  }

  \inferrule*[right=D-clear]{
    \mathsf{loc}_{V,H}(\ell)=\kappa
  }{
    (V,H,K,R)\xrightarrow{\ell.\mathsf{clear}()}
    (V,H,K[\kappa\mapsto\emptyset],R)
  }

  \inferrule*[right=D-disposeLoop]{
    \mathsf{loc}_{V,H}(\ell)=\kappa
  }{
    (V,H,K,R)\xrightarrow{\disposeLoop(\ell)}
    (V,H,K,R\setminus K(\kappa))
  }
  \end{mathpar}
  \caption{Run-time transitions for collection operations.}
  \label{fig:proof-dynamic-collection-rules}
\end{figure}

The disposal loop does not remove elements from the collection. Instead, it
removes their obligations from $R$, recording that they have been discharged.

\subsubsection{Method Bodies and Receiver Calls}

The transition relation also handles terminal returns. The special run-time
variable $\mathsf{ret}$ records the returned collection; it does not appear in
source programs.

\begin{figure}[H]
  \centering
  \footnotesize
  \def\MathparLineskip{\lineskiplimit=0.5em\lineskip=0.5em plus 0.1em}
  \begin{mathpar}
  \inferrule*[right=D-return]{
  }{
    (V,H,K,R)\xrightarrow{\return}(V,H,K,R)
  }

  \inferrule*[right=D-return-result]{
    V(\cvar)=\kappa
  }{
    (V,H,K,R)
      \xrightarrow{\mathsf{return}\ \cvar}
      (V[\mathsf{ret}\mapsto\kappa],H,K,R)
  }
  \end{mathpar}
  \caption{Run-time rules for terminal returns.}
  \label{fig:proof-dynamic-return-rules}
\end{figure}

A method starts with a fresh local map that binds $\mathsf{this}$ to the
receiver. A method other than \<close> also binds $p$ to the argument
collection. The caller and callee share $H$, $K$, and $R$.

\begin{figure}[H]
  \centering
  \footnotesize
  \def\MathparLineskip{\lineskiplimit=0.5em\lineskip=0.5em plus 0.1em}
  \begin{mathpar}
  \inferrule*[right=D-call-close]{
    V(u)=o \\
    \mathsf{class}_H(o)=C \\
    \mathcal M(C,\mathsf{close})=s_{\mathsf{close}};\return \\
    ([\mathsf{this}\mapsto o],H,K,R)
      \xrightarrow{s_{\mathsf{close}}}
      (V_{\mathsf{close}},H_1,K_1,R_1)
  }{
    (V,H,K,R)\xrightarrow{\mathsf{call}\ u.\mathsf{close}()}
    (V,H_1,K_1,R_1)
  }

  \inferrule*[right=D-call-method]{
    V(u)=o \\
    V(\cvar_x)=\kappa \\
    \mathsf{class}_H(o)=C \\
    \mathcal M(C,n)=
      (a,q_p\ p,q_r,s_n;\mathsf{return}\ \cvar_r) \\
    ([\mathsf{this}\mapsto o,p\mapsto\kappa],H,K,R)
      \xrightarrow{s_n}
      (V'_n,H_1,K_1,R_1) \\
    (V'_n,H_1,K_1,R_1)
      \xrightarrow{\mathsf{return}\ \cvar_r}
      (V_n,H_1,K_1,R_1)
  }{
    (V,H,K,R)\xrightarrow{
      \cvar_y:=\mathsf{call}\ u.n(\cvar_x)}
    (V[\cvar_y\mapsto V_n(\mathsf{ret})],H_1,K_1,R_1)
  }
  \end{mathpar}
  \caption{Run-time rules for method calls.}
  \label{fig:proof-dynamic-call-rules}
\end{figure}

\pagebreak[2]
\subsection{Static Analysis Judgment}

The method environment $\mathcal M$ does not change during the analysis, so it
is implicit in the judgment and rules below.
Let $\mu$ identify the body being checked: either $\mathsf{main}$ or a method $C.m$.
The judgment
\[
  \mu;S\vdash s\Rightarrow S'
\]
means that analyzing $s$ from state $S$ in body $\mu$
produces state $S'$. If no rule applies, the analysis rejects the
statement (i.e., reports an error).

\subsubsection{Structural, Resource, and Object Rules}

The first three rules handle \<skip>, sequencing, and branches. The
remaining rules update $\Lambda$ after resource and class-object operations.

\begin{figure}[H]
  \centering
  \footnotesize
  \begin{mathpar}
  \inferrule*[right=T-skip]{
  }{
    \mu;S
    \vdash\mathsf{skip}\Rightarrow S
  }

  \inferrule*[right=T-seq]{
    \mu;S
      \vdash s_1\Rightarrow S_1 \\
    \mu;S_1
      \vdash s_2\Rightarrow S_2
  }{
    \mu;S
      \vdash s_1;s_2\Rightarrow S_2
  }

  \inferrule*[right=T-if]{
    \mu;S
      \vdash s_1\Rightarrow S_1 \\
    \mu;S
      \vdash s_2\Rightarrow S_2
  }{
    \mu;S\vdash
    \mathsf{if}\ (*)\ \mathsf{then}\ s_1\ \mathsf{else}\ s_2
    \Rightarrow S_1\sqcup S_2
  }

  \inferrule*[right=T-newResource]{
    r\notin\Lambda
  }{
    \mu;(\Lambda,\Gamma)
    \vdash r:=\mathsf{newResource}()
    \Rightarrow(\Lambda\cup\{r\},\Gamma)
  }

  \inferrule*[right=T-closeResource]{
  }{
    \mu;(\Lambda,\Gamma)
    \vdash r.\mathsf{close}()
    \Rightarrow(\Lambda\setminus\{r\},\Gamma)
  }

  \inferrule*[right=T-rassign]{
    r_1\notin\Lambda
  }{
    \mu;(\Lambda,\Gamma)
    \vdash r_1:=r_2\Rightarrow(\Lambda,\Gamma)
  }

  \inferrule*[right=T-newObject]{
    x\notin\Lambda
  }{
    \mu;(\Lambda,\Gamma)
    \vdash x:=\mathsf{new}\ C()
    \Rightarrow(\Lambda,\Gamma)
  }

  \inferrule*[right=T-oassign]{
    x_1\notin\Lambda
  }{
    \mu;(\Lambda,\Gamma)
    \vdash x_1:=x_2\Rightarrow(\Lambda,\Gamma)
  }

  \end{mathpar}
  \caption{Structural, resource, and object rules.}
  \label{fig:proof-static-local-rules}
\end{figure}

An assignment may not overwrite a variable in $\Lambda$ because that
variable may be the only one responsible for an outstanding obligation.
Assignment creates an alias but leaves responsibility with the source
variable. As a result, closing through a different alias may leave an extra
responsibility in $\Lambda$ and cause the analysis to reject a safe program.
This conservative treatment simplifies the proof;
\Acrylic inherits RLC's more precise handling of such aliases~\cite{KelloggSSE2021}.

\subsubsection{Collection and Field Rules}

These rules update the state of collection variables and the current
receiver's collection field.

\begin{figure}[H]
  \centering
  \footnotesize
  \def\MathparLineskip{\lineskiplimit=0.55em\lineskip=0.55em plus 0.1em}
  \begin{mathpar}
  \inferrule*[right=T-newColl]{
    \Gamma(\cvar)\notin\{O,\top\}
  }{
    \mu;(\Lambda,\Gamma)
    \vdash\cvar:=\mathsf{newColl}()
    \Rightarrow(\Lambda,\Gamma[\cvar\mapsto\widehat O])
  }

  \inferrule*[right=T-fieldRead]{
    \Gamma(\cvar)\notin\{O,\top\}
  }{
    C.m;(\Lambda,\Gamma)
    \vdash\cvar:=\mathsf{this}.\mathsf{f}
    \Rightarrow(\Lambda,\Gamma[\cvar\mapsto N])
  }

  \inferrule*[right=T-fieldWrite-no-obligation]{
    \Gamma(\mathsf{this}.\mathsf{f})=\widehat O \\
    \Gamma(\cvar)=\widehat O
  }{
    C.m;(\Lambda,\Gamma)
    \vdash\mathsf{this}.\mathsf{f}:=\cvar
    \Rightarrow
    (\Lambda,
     \Gamma[\mathsf{this}.\mathsf{f}\mapsto\widehat O][\cvar\mapsto N])
  }

  \inferrule*[right=T-fieldWrite-obligated]{
    \mathcal M(C,m)=
      (\Creates,q_p\ p,q_r,b_m) \\
    \Gamma(\mathsf{this}.\mathsf{f})=\widehat O \\
    \Gamma(\cvar)=O
  }{
    C.m;(\Lambda,\Gamma)
    \vdash\mathsf{this}.\mathsf{f}:=\cvar
    \Rightarrow
    (\Lambda,
     \Gamma[\mathsf{this}.\mathsf{f}\mapsto O][\cvar\mapsto N])
  }

  \inferrule*[right=T-cassign]{
    \Gamma(\cvar_2)=q \\
    q\in\{N,\widehat O,O\} \\
    \cvar_1\neq\cvar_2 \\
    \Gamma(\cvar_1)\notin\{O,\top\}
  }{
    \mu;(\Lambda,\Gamma)
    \vdash\cvar_1:=\cvar_2
    \Rightarrow
    (\Lambda,\Gamma[\cvar_1\mapsto q][\cvar_2\mapsto N])
  }

  \inferrule*[right=T-addLocal]{
    \Gamma(\cvar)\in\{\widehat O,O\}
  }{
    \mu;(\Lambda,\Gamma)
    \vdash\cvar.\mathsf{add}(r)
    \Rightarrow
    (\Lambda\setminus\{r\},\Gamma[\cvar\mapsto O])
  }

  \inferrule*[right=T-addField]{
    \mathcal M(C,m)
      =(\Creates,q_p\ p,q_r,b_m) \\
    \Gamma(\mathsf{this}.\mathsf{f})\in\{\widehat O,O\}
  }{
    C.m;(\Lambda,\Gamma)
    \vdash\mathsf{this}.\mathsf{f}.\mathsf{add}(r)
    \Rightarrow
    (\Lambda\setminus\{r\},
     \Gamma[\mathsf{this}.\mathsf{f}\mapsto O])
  }

  \inferrule*[right=T-rremove]{
    \Gamma(\ell)\in\{\widehat O,O\} \\
    r\notin\Lambda
  }{
    \mu;(\Lambda,\Gamma)
    \vdash r:=\ell.\mathsf{rremove}()
    \Rightarrow(\Lambda\cup\{r\},\Gamma)
  }

  \inferrule*[right=T-dremove]{
    \Gamma(\ell)=\widehat O
  }{
    \mu;(\Lambda,\Gamma)
    \vdash\ell.\mathsf{dremove}(r)
    \Rightarrow(\Lambda,\Gamma)
  }

  \inferrule*[right=T-clear]{
    \Gamma(\ell)=\widehat O
  }{
    \mu;(\Lambda,\Gamma)
    \vdash\ell.\mathsf{clear}()
    \Rightarrow(\Lambda,\Gamma)
  }

  \inferrule*[right=T-disposeLoop]{
    \Gamma(\ell)\in\{\widehat O,O\}
  }{
    \mu;(\Lambda,\Gamma)
    \vdash\disposeLoop(\ell)
    \Rightarrow
    (\Lambda,\Gamma[\ell\mapsto\widehat O])
  }
  \end{mathpar}
  \caption{Collection and field rules.}
  \label{fig:proof-static-collection-rules}
\end{figure}

Collection assignment copies the source state to the destination.
If the source is owning, this transfers ownership to the destination and
changes the source to $N$; an $N$ source remains non-owning.
Reading a field produces an $N$ alias; it never
moves ownership out of the field.  Writing a field moves ownership in the
other direction and changes the source variable to $N$.

A field can be replaced only in state $\widehat O$, so no resource in the
old collection has an outstanding obligation.
Storing a collection in state $O$ requires the
current method to be annotated
\Creates, so its caller becomes responsible for the
resource obligations in the receiver's field. Storing a collection in state
$\widehat O$ introduces no such obligations.

Adding a resource removes $r$ from $\Lambda$ and changes the collection to
$O$. Thus, any responsibility held by $r$ moves to the collection.
Adding a resource directly to the receiver's field also
requires the current method to be annotated, and recording state $O$ prevents the field
from being overwritten later in the method.
A returning removal adds $r$ to $\Lambda$, moving responsibility in the other
direction. A discarding removal or \<clear> is allowed only in state
$\widehat O$.

\subsubsection{Method Calls}

At a call, the analysis uses the callee's summary $(a,q_p\ p,q_r)$ rather than
reanalyzing its body. The rules first handle the receiver and then the
argument and result.

\begin{figure}[H]
  \centering
  \footnotesize
  \begin{mathpar}
  \inferrule*[right=T-call-x-close]{
    \mathsf{class}(x)=C
  }{
    \mu;(\Lambda,\Gamma)
    \vdash \mathsf{call}\ x.\mathsf{close}()
    \Rightarrow(\Lambda\setminus\{x\},\Gamma)
  }

  \inferrule*[right=T-call-this-close]{
  }{
    C.m;(\Lambda,\Gamma)
    \vdash \mathsf{call}\ \mathsf{this}.\mathsf{close}()
    \Rightarrow
    (\Lambda,\Gamma[\mathsf{this}.\mathsf{f}\mapsto\widehat O])
  }
  \end{mathpar}
  \caption{Static call rules for \<close>.}
  \label{fig:proof-static-close-call-rules}
\end{figure}

Calling \<close> through an object variable removes that variable from
$\Lambda$. A call to $\mathsf{this}.\mathsf{close}()$ changes the current
field to $\widehat O$. The analysis permits repeated calls to \<close>:
once the obligation has been discharged, another call does not change the
obligation state.

\begin{figure}[H]
  \centering
  \footnotesize
  \def\MathparLineskip{\lineskiplimit=0.4em\lineskip=0.4em plus 0.1em}
  \begin{mathpar}
  \inferrule*[right=T-call-x-creates-N]{
    \mathsf{class}(x)=C \\
    \mathcal M(C,n)=
      (\Creates,
       N\ p,q_r,b_n) \\
    \Gamma(\cvar_y)\notin\{O,\top\}
  }{
    \mu;(\Lambda,\Gamma)
    \vdash \cvar_y:=\mathsf{call}\ x.n(\cvar_x)
    \Rightarrow
    (\Lambda\cup\{x\},\Gamma[\cvar_y\mapsto q_r])
  }

  \inferrule*[right=T-call-x-creates-O]{
    \mathsf{class}(x)=C \\
    \mathcal M(C,n)=
      (\Creates,
       O\ p,q_r,b_n) \\
    \Gamma(\cvar_x)\in\{\widehat O,O\} \\
    \Gamma(\cvar_y)\notin\{O,\top\}
  }{
    \mu;(\Lambda,\Gamma)
    \vdash \cvar_y:=\mathsf{call}\ x.n(\cvar_x)
    \Rightarrow
    (\Lambda\cup\{x\},
     \Gamma[\cvar_x\mapsto N][\cvar_y\mapsto q_r])
  }

  \end{mathpar}
  \caption{Static rules for annotated calls on an object variable.}
  \label{fig:proof-static-object-creates-call-rules}
\end{figure}

An annotated call through $x$ adds $x$ to $\Lambda$. The rule also updates
the argument and result.

\begin{figure}[H]
  \centering
  \footnotesize
  \def\MathparLineskip{\lineskiplimit=0.4em\lineskip=0.4em plus 0.1em}
  \begin{mathpar}
  \inferrule*[right=T-call-this-creates-N]{
    \mathcal M(C,m)=
      (\Creates,
       q'_p\ p',q'_r,b_m) \\
    \mathcal M(C,n)=
      (\Creates,
       N\ p,q_r,b_n) \\
    \Gamma(\cvar_y)\notin\{O,\top\}
  }{
    C.m;(\Lambda,\Gamma)
    \vdash \cvar_y:=\mathsf{call}\ \mathsf{this}.n(\cvar_x)
    \Rightarrow
    (\Lambda,\Gamma[\cvar_y\mapsto q_r]
                   [\mathsf{this}.\mathsf{f}\mapsto O])
  }

  \inferrule*[right=T-call-this-creates-O]{
    \mathcal M(C,m)=
      (\Creates,
       q'_p\ p',q'_r,b_m) \\
    \mathcal M(C,n)=
      (\Creates,
       O\ p,q_r,b_n) \\
    \Gamma(\cvar_x)\in\{\widehat O,O\} \\
    \Gamma(\cvar_y)\notin\{O,\top\}
  }{
    C.m;(\Lambda,\Gamma)
    \vdash \cvar_y:=\mathsf{call}\ \mathsf{this}.n(\cvar_x)
    \Rightarrow
    (\Lambda,\Gamma[\cvar_x\mapsto N]
                   [\cvar_y\mapsto q_r]
                   [\mathsf{this}.\mathsf{f}\mapsto O])
  }

  \end{mathpar}
  \caption{Static rules for annotated calls on $\mathsf{this}$.}
  \label{fig:proof-static-this-creates-field-call-rules}
\end{figure}

An annotated call on $\mathsf{this}$ is allowed only inside another annotated
method.  After the inner call, the current field has state $O$. When the outer
call returns, its caller becomes responsible for the resource obligations in
the receiver's field.

\begin{figure}[H]
  \centering
  \footnotesize
  \def\MathparLineskip{\lineskiplimit=0.4em\lineskip=0.4em plus 0.1em}
  \begin{mathpar}
  \inferrule*[right=T-call-ordinary-N]{
    \mathsf{class}(u)=C \\
    \mathcal M(C,m)=(\epsilon,N\ p,q_r,b_m) \\
    \Gamma(\cvar_y)\notin\{O,\top\}
  }{
    \mu;(\Lambda,\Gamma)
    \vdash \cvar_y:=\mathsf{call}\ u.m(\cvar_x)
    \Rightarrow(\Lambda,\Gamma[\cvar_y\mapsto q_r])
  }

  \inferrule*[right=T-call-ordinary-O]{
    \mathsf{class}(u)=C \\
    \mathcal M(C,m)=(\epsilon,O\ p,q_r,b_m) \\
    \Gamma(\cvar_x)\in\{\widehat O,O\} \\
    \Gamma(\cvar_y)\notin\{O,\top\}
  }{
    \mu;(\Lambda,\Gamma)
    \vdash \cvar_y:=\mathsf{call}\ u.m(\cvar_x)
    \Rightarrow
    (\Lambda,\Gamma[\cvar_x\mapsto N][\cvar_y\mapsto q_r])
  }

  \end{mathpar}
  \caption{Static rules for ordinary calls.}
  \label{fig:proof-static-ordinary-call-rules}
\end{figure}

A parameter declared \QualN does not take ownership of its argument, so
$\cvar_x$ retains its current state. A parameter declared \QualO takes ownership, so the caller's argument
changes to $N$. The result variable gets state $q_r$.

\subsubsection{Return Rules and Body Acceptance}

At a return, $\Lambda$ must be empty: every responsibility it held must have
been discharged or transferred.
No collection variable may remain in state $O$ or $\top$, except for an owning
collection being returned to the caller.  In a method other than \<close>, these checks do not require the
receiver's field to be obligation-free; the field may
remain in state $O$ until the receiver is closed.  The \<close> method
is different: it may return only when the field is in state $\widehat O$.
We write
\[
  \mu;S\vdash\tau\ \mathsf{ok}
\]
when body $\mu$ may return with $\tau$ from state $S$.  The rules below define
the allowed cases.
\begin{figure}[H]
  \centering
  \footnotesize
  \begin{mathpar}
  \inferrule*[right=T-return-main]{
    \Lambda=\emptyset \\
    \forall\cvar.\;
      \Gamma(\cvar)\notin\{O,\top\}
  }{
    \mathsf{main};(\Lambda,\Gamma)
    \vdash\return\ \mathsf{ok}
  }

  \inferrule*[right=T-return-N]{
    \mathcal M(C,m)=(a,q_p\ p,N,b_m) \\
    \Gamma(\cvar)=N \\
    \Lambda=\emptyset \\
    \forall\cvar'.\;
      \Gamma(\cvar')\notin\{O,\top\}
  }{
    C.m;(\Lambda,\Gamma)
    \vdash\mathsf{return}\ \cvar\ \mathsf{ok}
  }

  \inferrule*[right=T-return-O]{
    \mathcal M(C,m)=(a,q_p\ p,O,b_m) \\
    \Gamma(\cvar)\in\{\widehat O,O\} \\
    \Lambda=\emptyset \\
    \forall\cvar'\neq\cvar.\;
      \Gamma(\cvar')\notin\{O,\top\}
  }{
    C.m;(\Lambda,\Gamma)
    \vdash\mathsf{return}\ \cvar\ \mathsf{ok}
  }

  \inferrule*[right=T-return-close]{
    \Lambda=\emptyset \\
    \forall\cvar.\;
      \Gamma(\cvar)\notin\{O,\top\} \\
    \Gamma(\mathsf{this}.\mathsf{f})=\widehat O
  }{
    C.\mathsf{close};
      (\Lambda,\Gamma)
    \vdash\return\ \mathsf{ok}
  }

  \inferrule*[right=T-body]{
    \mu;S\vdash s\Rightarrow S' \\
    \mu;S'\vdash\tau\ \mathsf{ok}
  }{
    \mu;S\vdash s;\tau\ \mathsf{ok}
  }
  \end{mathpar}
  \caption{Static checks for terminal returns and complete bodies.}
  \label{fig:proof-static-return-rules}
\end{figure}

A program passes the static analysis when every method body and the
\<main> body pass the checks below. Each method body is checked once,
independently of its callers. The initial set $\Lambda$ is empty. A parameter
starts in the state corresponding to its declared qualifier. The
field of the current receiver starts in state $O$, because the method may be
called on an object whose field already contains an outstanding obligation.
Thus,
\[
\begin{array}{rcl}
\mathcal M(C,m)=(a,q_p\ p,q_r,b_m)
&\Longrightarrow&
C.m;
  (\emptyset,\bot_{\Gamma}[p\mapsto q_p][\mathsf{this}.\mathsf{f}\mapsto O])
  \vdash b_m\ \mathsf{ok},\\
\mathcal M(C,\mathsf{close})=b_{\mathsf{close}}
&\Longrightarrow&
C.\mathsf{close};
  (\emptyset,\bot_{\Gamma}[\mathsf{this}.\mathsf{f}\mapsto O])
  \vdash b_{\mathsf{close}}\ \mathsf{ok}.
\end{array}
\]
The body of \<main> starts with no responsibilities:
\[
  \mathsf{main};
  (\emptyset,\bot_{\Gamma})
  \vdash b_{\mathsf{main}}\ \mathsf{ok}.
\]
\subsection{Abstraction Relation}
\label{sec:proof-abstraction}

The abstraction relation states when a static state accounts for the
outstanding obligations in a run-time state.  We write
\[
  \sigma\models_{\mu} S,
\]
when $\sigma=(V,H,K,R)$ and $S=(\Lambda,\Gamma)$ satisfy
A1--A3 below in body $\mu$.  The current receiver is
$V(\mathsf{this})$; the body of \<main> has no receiver.
A location in state $\bot$ is unassigned.

We say that a variable or collection location \emph{covers} an obligation when
the static state assigns it responsibility for that obligation.  The
abstraction relation has three conditions: every obligation is covered,
$\widehat O$ describes an obligation-free collection, and collection
ownership is not duplicated.

\paragraph{A1 (Every outstanding obligation is covered).}
Every resource $\rho\in R$ is covered in one of three
ways:
\[
\begin{array}{ll}
\text{individual resource:}&
  \exists r.\;r\in\Lambda\land V(r)=\rho,\\[1mm]
\text{collection location:}&
  \exists\ell,\kappa.\;
  \mathsf{loc}_{V,H}(\ell)=\kappa
  \land\rho\in K(\kappa)
  \land\Gamma(\ell)\in\{O,\top\},\\[1mm]
\text{enclosing object:}&
  \exists x,o,\kappa.\;
  x\in\Lambda\land V(x)=o
  \land H(o,\mathsf{f})=\kappa\land\rho\in K(\kappa).
\end{array}
\]
The first case assigns the obligation to a resource variable.  The second
assigns it to a collection location in state $O$ or $\top$.  The third assigns
it to an object variable through the field containing the resource.

\paragraph{A2 ($\widehat O$ is obligation-free).}
If $\Gamma(\ell)=\widehat O$ and
$\mathsf{loc}_{V,H}(\ell)=\kappa$, then
\[
  K(\kappa)\cap R=\emptyset.
\]
Collections contain only resources, so no resource in a $\widehat O$
collection still needs to be closed.  Such a collection can be discarded or
replaced without losing an outstanding obligation.

\paragraph{A3 (Exact ownership).}
An owning collection has only one owning location.  More precisely, if two
owning locations in the current static state denote the same collection,
\[
  \Gamma(\ell_1),\Gamma(\ell_2)\in\{\widehat O,O\}
  \quad\text{and}\quad
  \mathsf{loc}_{V,H}(\ell_1)=\mathsf{loc}_{V,H}(\ell_2),
\]
then $\ell_1=\ell_2$.  Distinct existing heap fields contain distinct
collections:
\[
  H(o_1,\mathsf{f})=\kappa\land H(o_2,\mathsf{f})=\kappa
  \Longrightarrow o_1=o_2,
\]
and no owning local denotes a field collection:
\[
  H(o,\mathsf{f})=\kappa\land V(\cvar)=\kappa
  \Longrightarrow
  \Gamma(\cvar)\notin\{\widehat O,O\}.
\]
Thus, ownership may move between a local variable and a field, but it cannot
remain at both locations.  The location $\mathsf{this}.\mathsf{f}$ denotes the field
itself, not a second owner of the field's collection. Several object
variables may refer to the same object without violating A3. Although
$\top$ may cover an obligation in A1, it is not an owning state in A3.

During a method call, some responsibilities remain with the caller while the
callee receives others. To express this in the proof, we keep a caller frame
containing the caller's body name, local map, and static state during the call:
the state produced by the call's static rule, except that the result variable keeps
its old state until the call returns.
For calls to \<close>, the caller frame instead keeps its static state from
before the call.
Caller frames are only a proof device; they are not part of the run-time
state. A cover in A1 may come from the active body or any caller frame, and
A2 and A3 must hold across all of them. Each frame uses its own local map, so
variables with the same name in different frames are distinct. A field is
identified by its receiver object and field name.  Therefore, two frames using
the same receiver refer to the same field rather than to two field locations.
Since class objects are not passed as arguments, returned, or stored in fields,
and $\mathsf{this}$ is never assigned to an object variable, no object variable
denotes the receiver of its own frame or of that frame's callers.
When a call returns, the callee's locals are discarded and the caller's local
map is restored.

A1 ensures that no outstanding obligation is forgotten. A2 gives the
run-time meaning of $\widehat O$ and justifies discarding or replacing an
obligation-free collection. A3 ensures that ownership is not duplicated when
collections move between variables and fields.

\subsection{Preservation}

\paragraph{Lemma (preservation).}
Assume the method environment is well formed and every method body
passes its static check.  If
\[
  \sigma\models_{\mu} S,
  \qquad
  \sigma\xrightarrow{s}\sigma',
  \qquad
  \mu;S\vdash s\Rightarrow S',
\]
then
\[
  \sigma'\models_{\mu} S'.
\]

\paragraph{Proof sketch.}
The proof is by cases on the static rule for $s$.  For a method call, we also
use induction on the execution of the callee body.  In every case, we check
that the statement does not lose an obligation (A1), incorrectly mark an
obligated collection as $\widehat O$ (A2), or give one collection two owners
(A3).

\paragraph{Creating and discharging obligations.}
Allocating a resource adds a fresh $\rho$ to $R$ and adds $r$ to $\Lambda$,
so $r$ covers the new obligation.  Closing the resource removes both the
obligation and the responsibility held by $r$.  Resource assignment cannot
overwrite a responsible variable because its destination must not be in
$\Lambda$. The same check protects responsibilities held by object variables
during object assignment. Allocating a class object creates no resource
obligation. Its field holds a fresh collection, which cannot alias an
existing collection.

Adding a resource removes $r$ from $\Lambda$ and changes the collection to
$O$; the collection now covers the resource, and by A3 no other location in
state $\widehat O$ denotes the collection.  A returning removal adds $r$ to
$\Lambda$, so $r$ covers the removed resource.  A discarding removal and
\<clear> require $\widehat O$; A2 therefore shows that they discard no
outstanding obligation.  A disposal loop removes the obligations of all
elements from $R$ and changes the collection to $\widehat O$, preserving A1
and A2.

\paragraph{Moving collection ownership.}
Allocating a collection creates a fresh, empty collection in state
$\widehat O$.  Collection assignment copies the source state to the
destination and changes the source to $N$.  The destination cannot have state
$O$ or $\top$.  Replacing a destination in state $\widehat O$ is safe by A2,
and a destination in state $N$ or $\bot$ carries no responsibility. Since the source
stops owning the collection, the assignment preserves A3.

A field read creates only an $N$ alias.  A field write requires the old field
state to be $\widehat O$, so A2 makes replacing its collection safe.  By A3,
the source variable is the only owner of the new collection.  The write
makes the field the owner and changes the source to $N$.  A $\widehat O$
source leaves the field obligation-free.  Storing an $O$ source is allowed
only in an annotated method; the field then covers its resources until the
caller's object variable covers them.

\paragraph{Method calls and returns.}
While a callee executes, a caller frame retains the responsibilities that stay
with the caller.  An \QualN parameter does not take ownership of its argument,
so the call does not transfer responsibility. An \QualO parameter receives ownership: the caller's
argument becomes $N$, and the callee's parameter becomes the only owning
location.  Thus A1 continues to provide a cover and A3 continues to provide a
unique owner.  The caller and callee share $H$, $K$, and $R$.

The return checks require the callee to discharge or transfer every local
responsibility.  The only collection variable that may remain in state $O$ at
return is an owning collection being returned to the caller.  Its ownership
moves to the caller's result variable. As in collection assignment, the result
variable was not in state $O$ or $\top$ before the call, so overwriting it loses
no responsibility.  The callee's local map is then discarded and the caller's
map is restored.

After an annotated call on $x$, the static rule adds $x$ to $\Lambda$, so $x$
covers the resource obligations in the receiver's field. Since $V(x)$ is not
the receiver of the current body or of any caller frame, A3 implies that no
location in state $\widehat O$ in these frames denotes that field's collection,
preserving A2. After an annotated
call on $\mathsf{this}$, the static rule changes the current field to $O$, so
the field covers its resource obligations; the caller frame records this state
during the call, so A2 holds while the callee adds to the field. Such a call is allowed only inside
an annotated method. When that method returns, its caller becomes responsible
for the resource obligations in the receiver's field. The rules that add to
the current field or store an $O$ collection there also require the current
method to be annotated, so an ordinary method cannot create an uncovered
field obligation.

The body of \<close> can return only when the field is $\widehat O$.
By A2, no resource in the field then has an outstanding obligation. A call
through $x$ removes $x$ from $\Lambda$; a call through $\mathsf{this}$ changes
the field to $\widehat O$. Other caller responsibilities remain in their frames.
Closing through an alias may leave another alias in $\Lambda$, which is
conservative.

\paragraph{Branches and sequencing.}
At run time, only one branch executes. The static rule joins the states from
both branches. Their $\Lambda$ components join by union and their $\Gamma$
components join pointwise. If a location is owning on one path and non-owning on another,
its joined state is $\top$.
This state can still cover an obligation under A1, but operations that
require ownership reject it, as do the return rules.  A joined location has
state $\widehat O$ only if every incoming non-$\bot$ state is
$\widehat O$. A location in state $\bot$ has not been assigned on that path,
so A2 is preserved.  Conflicting ownership joins to $\top$ rather
than producing two owning locations, so A3 is also preserved.  The sequencing
cases follow by induction. \qed

\paragraph{Corollary (execution to a return).}
Suppose $b=s;\tau$ and
\[
  \sigma\models_{\mu}S,
  \qquad
  \mu;S\vdash b\ \mathsf{ok},
  \qquad
  \sigma\xrightarrow{s}\sigma_1,
  \qquad
  \sigma_1\xrightarrow{\tau}\sigma'.
\]
Then there is a static state $S_r$ such that
$\sigma'\models_{\mu}S_r$, and $S_r$ satisfies the premises of the static
return rule for the terminal return in $b$.

\paragraph{Proof sketch.}
Since $b=s;\tau$, rule T-body gives a state $S_r$ such that
$\mu;S\vdash s\Rightarrow S_r$ and
$\mu;S_r\vdash\tau\ \mathsf{ok}$, and preservation relates the state after
$s$ to $S_r$. The static return rule supplies its premises.
The transition for $\tau$ changes at most the special variable $\mathsf{ret}$
(when a collection is returned), so the abstraction relation still holds. \qed

\subsection{Soundness}

\paragraph{Theorem (soundness).}
Assume that $\mathcal M$ is well formed, every method body
passes its static check, and
\[
  \mathsf{main};
  (\emptyset,\bot_{\Gamma})
  \vdash b_{\mathsf{main}}\ \mathsf{ok}.
\]
Write $b_{\mathsf{main}}=s_{\mathsf{main}};\return$. If
\[
  (\emptyset,\emptyset,\emptyset,\emptyset)
  \xrightarrow{s_{\mathsf{main}}}
  \sigma_1,
  \qquad
  \sigma_1\xrightarrow{\return}
  (V,H,K,R),
\]
then
\[
  R=\emptyset.
\]

\paragraph{Proof sketch.}
The empty run-time state and the initial static state
$(\emptyset,\bot_{\Gamma})$ satisfy A1--A3.  Apply
the execution-to-a-return corollary to \<main>.  The static return rule
requires $\Lambda$ to be empty and every collection variable to have a state
other than $O$ or $\top$.  The body of \<main> has no receiver and no
caller frame.  Thus none of the covers listed in A1 exists.  Since every
resource in $R$ would need such a cover, $R$ must be empty, so the program is
leak-free. \qed

\flushbottom

\end{document}